%% file: main.tex
\documentclass[11pt,a4paper]{article}

\usepackage[T1]{fontenc}
\usepackage[utf8]{inputenc}
\usepackage{lmodern}
\ifdefined\pdfglyphtounicode
  \pdfglyphtounicode{parenleftbig}{0028}
  \pdfglyphtounicode{parenleftBig}{0028}
  \pdfglyphtounicode{parenleftbigg}{0028}
  \pdfglyphtounicode{parenleftBigg}{0028}
  \pdfglyphtounicode{parenrightbig}{0029}
  \pdfglyphtounicode{parenrightBig}{0029}
  \pdfglyphtounicode{parenrightbigg}{0029}
  \pdfglyphtounicode{parenrightBigg}{0029}
  \pdfglyphtounicode{bracketleftbig}{005B}
  \pdfglyphtounicode{bracketleftBig}{005B}
  \pdfglyphtounicode{bracketleftbigg}{005B}
  \pdfglyphtounicode{bracketleftBigg}{005B}
  \pdfglyphtounicode{bracketrightbig}{005D}
  \pdfglyphtounicode{bracketrightBig}{005D}
  \pdfglyphtounicode{bracketrightbigg}{005D}
  \pdfglyphtounicode{bracketrightBigg}{005D}
  \pdfglyphtounicode{braceleftbig}{007B}
  \pdfglyphtounicode{braceleftBig}{007B}
  \pdfglyphtounicode{braceleftbigg}{007B}
  \pdfglyphtounicode{braceleftBigg}{007B}
  \pdfglyphtounicode{bracerightbig}{007D}
  \pdfglyphtounicode{bracerightBig}{007D}
  \pdfglyphtounicode{bracerightbigg}{007D}
  \pdfglyphtounicode{bracerightBigg}{007D}
  \pdfglyphtounicode{ceilingleftbig}{2308}
  \pdfglyphtounicode{ceilingleftBig}{2308}
  \pdfglyphtounicode{ceilingleftbigg}{2308}
  \pdfglyphtounicode{ceilingleftBigg}{2308}
  \pdfglyphtounicode{ceilingrightbig}{2309}
  \pdfglyphtounicode{ceilingrightBig}{2309}
  \pdfglyphtounicode{ceilingrightbigg}{2309}
  \pdfglyphtounicode{ceilingrightBigg}{2309}
  \pdfglyphtounicode{radicalbig}{221A}
  \pdfglyphtounicode{radicalBig}{221A}
  \pdfglyphtounicode{radicalbigg}{221A}
  \pdfglyphtounicode{radicalBigg}{221A}
  \pdfglyphtounicode{parenlefttp}{239B}
  \pdfglyphtounicode{parenleftbt}{239D}
  \pdfglyphtounicode{parenrighttp}{239E}
  \pdfglyphtounicode{parenrightbt}{23A0}
  \pdfglyphtounicode{vextendsingle}{007C}
  \pdfglyphtounicode{summationtext}{2211}
  \pdfglyphtounicode{summationdisplay}{2211}
  \pdfglyphtounicode{producttext}{220F}
  \pdfglyphtounicode{productdisplay}{220F}
  \pdfglyphtounicode{uniontext}{22C3}
  \pdfglyphtounicode{uniondisplay}{22C3}
\fi
\usepackage[margin=28mm]{geometry}
\usepackage{amsmath,amssymb,amsthm}
\usepackage{mathtools}
\usepackage{enumitem}
\usepackage[ruled,vlined,linesnumbered,noend]{algorithm2e}
\DontPrintSemicolon
\SetAlFnt{\small}
\SetKwInput{Input}{Input}
\SetKwInput{Output}{Output}
\SetKwFor{ForEach}{for each}{do}{end for}
\usepackage[colorlinks=true,linkcolor=blue,citecolor=blue,urlcolor=black,
  pdftitle={From One-Bit Selection to Total Search with Few Solutions},pdfauthor={Valery (Binyamin) Grishin, Aryeh Lev Zabokritskiy (Yohananov)},pdflang={en-GB}]{hyperref}

\newtheorem{theorem}{Theorem}[section]
\newtheorem{lemma}[theorem]{Lemma}
\newtheorem{proposition}[theorem]{Proposition}
\newtheorem{corollary}[theorem]{Corollary}
\theoremstyle{definition}
\newtheorem{definition}[theorem]{Definition}

\theoremstyle{remark}
\newtheorem{remark}[theorem]{Remark}
\numberwithin{equation}{section}

\newcommand{\N}{\mathbb{N}}
\newcommand{\F}{\mathbb{F}}
\newcommand{\E}{\mathbb{E}}
\newcommand{\bits}{\{0,1\}}
\newcommand{\pmone}{\{-1,1\}}
\newcommand{\eps}{\varepsilon}
\newcommand{\abs}[1]{\lvert #1\rvert}
\newcommand{\norm}[1]{\lVert #1\rVert}
\newcommand{\floor}[1]{\lfloor #1\rfloor}
\newcommand{\ceil}[1]{\lceil #1\rceil}
\newcommand{\ind}[1]{\mathbf{1}[#1]}
\newcommand{\Tr}{\operatorname{Tr}}
\newcommand{\Qp}{\mathsf{Q}'}
\newcommand{\Qh}{\mathsf{Q}}
\newcommand{\cP}{\mathrm{P}}
\newcommand{\NP}{\mathrm{NP}}
\newcommand{\coNP}{\mathrm{coNP}}
\newcommand{\BQP}{\mathrm{BQP}}
\newcommand{\QMA}{\mathrm{QMA}}
\newcommand{\coQMA}{\mathrm{coQMA}}
\newcommand{\TFNP}{\mathrm{TFNP}}

\newcommand{\UP}{\mathrm{UP}}
\newcommand{\coUP}{\mathrm{coUP}}
\newcommand{\cC}{\mathcal{C}}
\newcommand{\cD}{\mathcal{D}}
\newcommand{\Legal}{\cC_{\mathrm{leg}}}
\newcommand{\Sol}{\operatorname{Sol}}
\newcommand{\row}{\operatorname{row}}
\newcommand{\code}{\operatorname{code}}
\newcommand{\Heavy}{\operatorname{Heavy}}
\newcommand{\rec}{\operatorname{rec}}
\newcommand{\FamOp}{\operatorname{fam}}

\title{From One-Bit Selection\\ to Total Search with Few Solutions}
\author{
  \normalsize Valery (Binyamin) Grishin\\[0.5em]
  \small Department of Computer Science, Tel-Hai University of Kiryat Shmona\\
  \small in the Galilee, Kiryat Shmona, Israel\\[0.25em]
  \small\href{mailto:valerig.tech@gmail.com}{\texttt{valerig.tech@gmail.com}}\\[1em]
  \normalsize Aryeh Lev Zabokritskiy (Yohananov)\\[0.5em]
  \small Department of Computer Science, MIGAL--Galilee Research Institute,\\
  \small Kiryat Shmona, Israel, and Department of Computer Science, Tel-Hai\\
  \small University of Kiryat Shmona in the Galilee, Kiryat Shmona, Israel\\[0.25em]
  \small\href{mailto:yuhanalev@telhai.ac.il}{\texttt{yuhanalev@telhai.ac.il}}\\[0.5em]
  \small ORCID: \href{https://orcid.org/0000-0003-3151-6192}{0000-0003-3151-6192}
}
\date{}

\begin{document}
\maketitle

\input{sec-abstract}



\input{sec-intro}
\input{sec-prelim}
\input{sec-log}
\input{sec-oracle}
\input{sec-cert}
\input{sec-invariant}
\input{sec-merge}
\input{sec-labels}
\input{sec-window}
\input{sec-conclusion}

\clearpage
\bibliographystyle{plain}
\bibliography{refs}

\end{document}

%% file: sec-abstract.tex
\begin{abstract}
Suppose that for every $\TFNP$ problem we can compute the first bit
of some solution in polynomial time. We show that this one-bit selection
hypothesis gives a polynomial-time algorithm for finding a whole solution
when each input of length $n$ has $O(\log n)$ solutions. For total nondeterministic
polynomial-time transducers, whose outputs need not be efficiently
verifiable, Fenner et al.\ showed that the same hypothesis suffices to
select among constantly many distinct outputs. For polynomial-time computable bounds on the two counts, we prove that
both thresholds are sharp even against polynomial-time quantum algorithms
relative to a single computable oracle satisfying one-bit selection and
$\cP=\BQP=\NP\cap\coNP=\QMA\cap\coQMA$.
If the solution bound $s(n)$ grows at most polynomially and $s(n)/\log n$
is unbounded, we construct a problem on which each such algorithm succeeds
with probability at most $2^{-\Omega(s(n))}$ at infinitely many lengths.
\end{abstract}

%% file: sec-intro.tex
\section{Introduction}\label{sec:intro}

In a \emph{total search problem} every input has a solution, solutions
have polynomially bounded length, and we can test them in polynomial time.
Megiddo and Papadimitriou~\cite{MegiddoPapadimitriou1991} introduced the
class $\TFNP$ of these problems. Suppose we can compute the first bit of
some solution in polynomial time for every such problem. Can we then find
a whole solution? If the only solutions are $01$ and $10$, asking for
the bits separately may give $00$. Asking instead for a solution extending
a given prefix poses a different difficulty. Some prefixes have no
extension, so this new search problem need not be total.

Fortnow and Rogers~\cite{FortnowRogers2002} showed that the first-bit
hypothesis is equivalent to polynomial-time separability of every disjoint
pair of $\coNP$ languages. Following Fenner, Fortnow, Naik and
Rogers~\cite{FennerFortnowNaikRogers2003}, we write $\Qp$ for this
hypothesis, which we call \emph{one-bit selection}, and $\Qh$ for
polynomial-time solvability of every total search problem.
Fenner et al.\ asked for an oracle relative to which $\Qp$ holds and $\Qh$ fails.
Egidy, Gla{\ss}er and
Pleyer~\cite{EgidyGlasserPleyer2026} constructed such an oracle.
Their hard problem has solutions of length $O(\log^2 n)$ on inputs of length
$n$. Whether $\Qp$ implies $\Qh$ without an oracle remains open.

For comparison, consider a nondeterministic polynomial-time machine,
or \emph{transducer}. Its \emph{labels} are the distinct outputs of
its accepting computations.
A transducer is \emph{total} if every input has a label. A \emph{selector}
returns one such label. An accepting computation certifies a label, but
the label alone need not be easy to check. In these terms, $\Qp$ asserts
that every total transducer with single-bit labels has a polynomial-time
selector. Fenner et al.~\cite{FennerFortnowNaikRogers2003} proved that
$\Qp$ suffices for any constant bound on the number of labels and asked
whether some nonconstant bound would suffice.

How many solutions or labels can one-bit selection handle, and how much
does efficient verification help? We first consider verifiable solutions.

\begin{theorem}\label{thm:log}
Assume $\Qp$. Let $R$ be a total search problem in which every input of length $n$ has $O(\log n)$
solutions. Then $R$ is solved by a function computable in polynomial time.
\end{theorem}

For labels, the constant bound already covers every bounded function.
We show that $\Qp$ suffices even for a computable bound tending to
infinity (Section~\ref{sec:conclusion}). The time needed to compute the
bound matters. For bounds computable in polynomial time from $1^n$,
the next theorem shows that the logarithmic threshold for solutions
and the constant threshold for labels are both sharp relative to a
single oracle, even for quantum algorithms.
A \emph{quantum verifier} is a polynomial-time quantum procedure that
accepts or rejects an input accompanied by a quantum witness.

\begin{theorem}\label{thm:oracle}
There is a computable oracle $A$ with the following properties.
\begin{enumerate}[label=\textup{(\alph*)},leftmargin=2.2em]
\item\label{it:i-sel} \emph{Selection.} Let $V^0$ and $V^1$ be quantum verifiers such that, relative
  to $A$, for every input at least one of them accepts some witness with probability at least
  $2/3$. Then some deterministic polynomial-time machine with oracle $A$ outputs, on every input, a bit $b$ such
  that $V^b$ accepts some witness with probability greater than $1/2$. Consequently, relative to
  $A$, the hypothesis $\Qp$ holds, every two disjoint languages in $\coQMA$ are separated by a
  language in $\cP$, and
  \[
     \cP=\BQP=\NP\cap\coNP=\QMA\cap\coQMA .
  \]
\item\label{it:i-sol} \emph{Solutions.} Let $s\colon\N\to\N$ be computable in polynomial time and
  polynomially bounded, with $s\ge1$ and $s(n)/\log n$ unbounded. Then there is a search problem
  that is total relative to $A$, with solutions that are tested in polynomial time with oracle $A$,
  in which every input of length $n$ has at most $s(n)$ solutions, such that for every polynomial-time quantum algorithm $M$ there are a constant $c>0$
  and infinitely many $n$, along which $s(n)/\log n$ tends to infinity, with
  \[
     \Pr\bigl[\,M^A(1^n)\text{ is a solution of }1^n\,\bigr]\le2^{-c\,s(n)} .
  \]
\item\label{it:i-lab} \emph{Labels.} Let $f\colon\N\to\N$ be computable in polynomial time and
  unbounded, with $f\ge1$. Then there is a transducer that is total relative to $A$ and has at most
  $f(n)$ values on inputs of length $n$, such that for every polynomial-time quantum algorithm $M$
  and every $\delta>0$ there are infinitely many $n$ for which $M^A(1^n)$ is a value of the
  transducer on $1^n$ with probability less than~$\delta$.
\end{enumerate}
\end{theorem}

Theorem~\ref{thm:log} and the constant-label theorem both relativize,
so parts~\ref{it:i-sol} and~\ref{it:i-lab} give sharp thresholds for
relativizing arguments. For example, $\Qp$ lets us find a solution among
$O(\log\log n)$ possibilities, yet the hard transducer in
part~\ref{it:i-lab} can have that few labels.
To exclude bounded-error algorithms in part~\ref{it:i-sol} without
restricting the growth of $s$, replace $s(n)$ by $\min\{s(n),n+1\}$.
Its ratio to $\log n$ is still unbounded.

By part~\ref{it:i-sol}, $\Qh$ fails relative to $A$ despite the equalities
in part~\ref{it:i-sel}. For every unbounded polynomial-time computable $b$
with $b(n)\le n$, part~\ref{it:i-lab} gives a total search problem relative
to $A$ for which no polynomial-time quantum algorithm finds the first
$b(n)$ bits of a solution with bounded error on every input.
We give no time bound for computing $A$. Without an oracle, both
$\cP=\NP\cap\coNP$ and $\NP\cap\coNP\subseteq\BQP$ remain open.

A lower bound on the number of solutions lets us go further.
Suppose the count lies in $[L,K]$, where $1\le L\le K$ are polynomially
bounded and computable in polynomial time from $1^n$. We show that $\Qp$
suffices to find a solution in polynomial time when $(K-L)^2/K=O(\log n)$.
For $K=n^2$ the window can have width of order $n\sqrt{\log n}$. Our oracle
gives a hard problem in every window with $K/L$ outside $O(\log n)$.
Whether this condition on $(K-L)^2/K$ is sharp relative to an oracle
remains open for $K/L=O(\log n)$.

In our single-layer query model, between $L$ and $K$ of $N$ names are
marked. A quantum algorithm must find a marked name with probability
at least $2/3$. It can query membership and a table of predicate values.
Before the algorithm starts, an adversary chooses $L$ marked names
for each predicate, which returns a bit on those names. The sets can
differ across predicates, and no predicate can inspect other answers.
For suitable predicates $O(e^{(K-L)^2/(2K)})$ queries suffice.
If $N\ge2^{3K}$ every family requires at least $e^{(K-L)^2/(4K)}/7$ queries.

Section~\ref{sec:prelim} gives the definitions and the constant-label theorem.
Section~\ref{sec:log} proves Theorem~\ref{thm:log}.
Sections~\ref{sec:oracle}--\ref{sec:labels} prove Theorem~\ref{thm:oracle}.
Section~\ref{sec:window} treats windows and query bounds.
Section~\ref{sec:conclusion} discusses open problems and shows why
the time needed to compute a label bound matters.

%% file: sec-prelim.tex
\section{Preliminaries}\label{sec:prelim}

\subsection{Conventions}

Strings are over $\bits$, and $\abs{x}$ is the length of a string $x$. Logarithms written $\log$
are to base $2$, and $[r]\coloneqq\{1,\dots,r\}$. A function $s\colon\N\to\N$ is
\emph{polynomial-time computable} if $s(n)$ can be computed from $1^n$ in polynomial time without an oracle,
and \emph{polynomially bounded} if $s(n)\le n^{c}+c$ for some constant $c$. In asymptotic
bounds such as $O(\log n)$ the logarithm is understood as $\max\{1,\log n\}$.

An \emph{oracle} is a set $A$ of strings. We identify it with its characteristic function, so
that $A(z)\in\bits$ for every string $z$. A \emph{table through length $h$} is a function $R$ that
assigns a bit $R(z)$ to every string $z$ of length at most $h$, that is, a partial oracle with
domain $\bits^{\le h}$. An oracle or a longer table \emph{extends} $R$ if it agrees with $R$ on these
strings. A machine that never queries a string longer than $h$ can be run with a table through
length $h$ in place of an oracle, and we do so freely. All machines in this paper carry an explicit
polynomial clock, and all definitions below relativize by giving every machine involved access to
the same oracle.

\subsection{Total search and one-bit selection}

\begin{definition}\label{def:search}
A \emph{search problem} is a relation $R\subseteq\bits^*\times\bits^*$ that is decidable in
polynomial time and for which some polynomial $p$ satisfies $\abs{y}\le p(\abs{x})$ whenever
$(x,y)\in R$. The \emph{solutions} of an input $x$ form the set $\Sol_R(x)\coloneqq\{y:(x,y)\in R\}$.
The problem is \emph{total} if every input has a solution, and it is \emph{solved} by a function
$f$ if $f(x)\in\Sol_R(x)$ for every $x$.
\end{definition}

\begin{definition}\label{def:transducer}
A \emph{transducer} is a nondeterministic polynomial-time Turing machine $N$ each of whose accepting
computations writes an output string. The \emph{values} of $N$ on an input $x$ are the outputs of
its accepting computations on $x$; they form the set $\operatorname{val}_N(x)$, so that a string
written by several accepting computations is counted once. The transducer is
\emph{total} if every input has a value, \emph{binary} if every value is a single bit, and it has
\emph{at most $f(n)$ values} if $\abs{\operatorname{val}_N(x)}\le f(\abs{x})$ for every $x$. A
\emph{selector} for a total transducer $N$ is a function $g$ with $g(x)\in\operatorname{val}_N(x)$
for every $x$.
\end{definition}

For a search problem the test is $(x,y)\in R$. For a transducer,
$y\in\operatorname{val}_N(x)$ instead asks whether some accepting
computation writes $y$. We use \emph{solution} for the checkable string
and \emph{label} for the transducer value. In the terminology of multivalued
functions a selector is a single-valued refinement~\cite{FennerFortnowNaikRogers2003,Selman1994}.

\begin{definition}\label{def:Qp}
\emph{One-bit selection}, written $\Qp$, is the hypothesis that every total binary transducer
has a selector computable in polynomial time, that is, a polynomial-time computable function that
chooses, on every input, a bit output by some accepting computation of the transducer. For an oracle $A$, the hypothesis $\Qp$ \emph{holds
relative to $A$} if every binary transducer that is total with oracle $A$ has a selector computable
in polynomial time with oracle $A$.
\end{definition}

To see the equivalence with the first-bit formulation, given a total
search problem let a transducer guess and check a solution and write its
first bit, using $0$ for the empty string. Conversely, given a total binary
transducer, take its accepting computations, each preceded by its output
bit, as the solutions of a total search problem. The first bit selects a
value, and finding the whole solution does so as well. Hence $\Qh$ implies
$\Qp$.

The next proposition is due to Fenner, Fortnow, Naik and
Rogers~\cite{FennerFortnowNaikRogers2003}. We use their binary search idea
with a different rule for discarding values.

\begin{proposition}\label{prop:constk}
Assume $\Qp$ and let $k\ge1$ be a constant. Every total transducer with at most $k$ values has a
selector that is computable in polynomial time.
\end{proposition}

\begin{proof}
We use induction on $k$. Fix such a transducer $N$. By reversible padding, view its values
on input $x$ as integers in $[0,2^p-1]$ for a polynomial $p=p(\abs{x})$.
On input $(x,t)$ with $-1\le t\le2^p-1$, a binary transducer guesses an accepting
computation of $N(x)$ with value $y$ and writes the bit $\ind{y\le t}$.
It writes $0$ on all other inputs. By $\Qp$ it has a polynomial-time selector.

At the two endpoints the selector must answer $0$ and $1$, respectively.
Bisect the interval, always retaining endpoints with these answers, until they are $z-1,z$.
This takes $p$ steps and does not require the selector to be monotone.
Some value is at least $z$, and some value is at most $z$.
Thus for $k=1$ we can decode and return the value represented by $z$.

For $k\ge2$ construct a transducer that computes $z$ and guesses a certified value $y\le z$.
It writes $y$ if $y=z$ or if it also guesses an accepting computation with value greater than $z$.
If a larger value exists, this keeps precisely the nonempty set of values at most $z$
and discards at least one. Otherwise $z$ is the maximum and only $z$ is kept.
In either case the new transducer is total with at most $k-1$ values.
Its selector, supplied by induction, selects a value of $N$ after undoing the padding.
\end{proof}

The proposition applies whenever the number of values is bounded, whether or not the bound depends
on the length of the input: a transducer with at most $f(n)\le k$ values on inputs of length $n$ has
at most $k$ values. The proof nests a number of selectors that grows with $k$, each defined from
the previous ones, and this is why the proof does not extend to an unbounded number of values.

\subsection{Quantum verifiers and algorithms}

We fix a finite universal set of quantum gates whose matrix entries are algebraic numbers and with
which the NOT, Toffoli and Hadamard gates are implemented exactly, for instance the Hadamard gate, the $T$
gate and the controlled NOT gate. An
\emph{oracle circuit} consists of gates from this set and of oracle gates; an oracle gate maps
$\lvert z\rangle\lvert c\rangle$ to $\lvert z\rangle\lvert c\oplus A(z)\rangle$ for an address $z$
and a bit $c$. In the number of gates of a circuit, an oracle gate whose addresses have length $r$
is counted as $r+1$ gates, so that a circuit with at most $t$ gates queries only addresses of
length at most~$t$. A \emph{polynomial-time quantum algorithm} is a deterministic polynomial-time
procedure that maps an input $x$ to an oracle circuit; the circuit is applied to the all-zero
state, and an output register is measured in the computational basis. The algorithm has access
to the oracle only through the oracle gates of its circuit; classical queries are the special case
of oracle gates applied to basis states. A \emph{polynomial-time
quantum verifier} $V$ is defined in the same way, except that the circuit also acts on a witness
register, and that it \emph{accepts} if a designated output qubit is measured as~$1$. For an oracle
$A$ we write
\[
  \lambda_V(x;A)
\]
for the maximum, over all states of the witness register, of the probability that $V$ accepts $x$
with oracle $A$. The maximum is the largest eigenvalue of a positive semidefinite matrix whose
entries are determined by the circuit and by the finitely many oracle values it can query; it is
attained by a pure state.

A language $L$ belongs to $\QMA^A$ if some polynomial-time quantum verifier $V$ satisfies
$\lambda_V(x;A)\ge2/3$ for $x\in L$ and $\lambda_V(x;A)\le1/3$ for $x\notin L$, and to $\coQMA^A$ if
its complement belongs to $\QMA^A$. A language belongs to $\BQP^A$ if some polynomial-time quantum
algorithm outputs the correct membership bit with probability at least $2/3$ on every input. The
inclusions $\cP^A\subseteq\BQP^A\subseteq\QMA^A\cap\coQMA^A$ and
$\NP^A\cap\coNP^A\subseteq\QMA^A\cap\coQMA^A$ hold for every oracle $A$.

A binary transducer $N$ gives a verifier for each possible value $b\in\bits$. Let $V$ use a reversible
circuit of NOT, Toffoli and oracle gates to test whether its witness register holds
an accepting computation of $N$ on $x$ that writes $b$. The
acceptance probability of a witness state is then the probability that a measurement of the state
in the computational basis yields such a computation. Hence $\lambda_V(x;A)=1$ when $b$ is a
value of $N$ on $x$, and $\lambda_V(x;A)=0$ otherwise.

\subsection{Two standard tools}

The first tool compares the runs of one oracle circuit on two tables. It is the hybrid argument of
Bennett, Bernstein, Brassard and Vazirani~\cite{BennettBernsteinBrassardVazirani1997}.

\begin{lemma}[Query hybrid]\label{lem:hybrid}
Consider an oracle circuit with $T$ oracle gates and a fixed initial state. For a table $R$ let
$\psi_R$ be the final state of the run with $R$, and let $p^R_i(z)$ be the probability that a
measurement of the address register just before the $i$th oracle gate of this run gives~$z$. Then
for all tables $R$ and $R'$,
\begin{equation}\label{eq:hybrid}
  \norm{\psi_R-\psi_{R'}}^2\;\le\;4T\sum_{i=1}^{T}\ \sum_{z:\,R(z)\ne R'(z)}p^R_i(z).
\end{equation}
Moreover, for every orthogonal projector $\Pi$,
\begin{equation}\label{eq:proj}
  \bigl\lvert\,\norm{\Pi\psi_R}^2-\norm{\Pi\psi_{R'}}^2\bigr\rvert\le\norm{\psi_R-\psi_{R'}}
  \qquad\text{and}\qquad
  \norm{\Pi\psi_{R'}}^2\le2\norm{\Pi\psi_R}^2+2\norm{\psi_R-\psi_{R'}}^2 .
\end{equation}
\end{lemma}

\begin{proof}
Let $\phi_i$ be the state of the run with $R$ just before the $i$th oracle gate, and let $O_R$ and
$O_{R'}$ be the two oracle gates. For $0\le i\le T$ let $\psi^{(i)}$ be the final state of the run
that uses $R$ in the first $i$ oracle gates and $R'$ in the remaining ones, so that
$\psi^{(T)}=\psi_R$ and $\psi^{(0)}=\psi_{R'}$. The states $\psi^{(i)}$ and $\psi^{(i-1)}$ arise
from $O_R\phi_i$ and $O_{R'}\phi_i$ by the same unitary, hence
$\norm{\psi^{(i)}-\psi^{(i-1)}}=\norm{(O_R-O_{R'})\phi_i}$. The operator $O_R-O_{R'}$ vanishes on
addresses where the tables agree and has norm at most $2$, so this quantity is at most
$2\bigl(\sum_{z:R(z)\ne R'(z)}p^R_i(z)\bigr)^{1/2}$. The triangle inequality and the
Cauchy--Schwarz inequality give~\eqref{eq:hybrid}.

For unit vectors $\psi,\psi'$ the difference $\norm{\Pi\psi}^2-\norm{\Pi\psi'}^2$ is at most the
trace distance $(1-\abs{\langle\psi,\psi'\rangle}^2)^{1/2}$ of the two pure states, and
$1-\abs{\langle\psi,\psi'\rangle}^2\le2-2\abs{\langle\psi,\psi'\rangle}\le\norm{\psi-\psi'}^2$.
This is the first part of~\eqref{eq:proj}. The second part follows from
$\norm{\Pi\psi'}\le\norm{\Pi\psi}+\norm{\psi-\psi'}$ and $(\alpha+\beta)^2\le2\alpha^2+2\beta^2$.
\end{proof}

In Sections~\ref{sec:invariant}, \ref{sec:labels} and~\ref{sec:window} the lemma is applied to a
fixed table and a random table that differs from it at each address only with small probability.
We state this case separately.

\begin{corollary}[Averaged hybrid]\label{cor:avghybrid}
Consider an oracle circuit with $T$ oracle gates and a fixed initial state, a fixed table $R$, and
a random table $X$ such that $\Pr[X(z)\ne R(z)]\le\eps$ for every address $z$ that the circuit can
query. Then, with $\psi_R$ and $\psi_X$ as in Lemma~\ref{lem:hybrid},
\[
  \E\,\norm{\psi_R-\psi_X}^2\le4T^2\eps\qquad\text{and}\qquad\E\,\norm{\psi_R-\psi_X}\le2T\sqrt{\eps} .
\]
Draw a set $B$ of outputs jointly with $X$ before running the circuit, with
$\Pr[y\in B]\le\rho$ for every output $y$. Then the expected probability of an output
in $B$ with table $X$ is at most
\[
   \min\{\rho+2T\sqrt{\eps},\,2\rho+8T^2\eps\}.
\]
\end{corollary}

\begin{proof}
Apply~\eqref{eq:hybrid} to $R$ and each value of $X$, and take expectations. The probabilities
$p^R_i(z)$ belong to the run with the fixed table $R$, so they are not random, and for each $i$
they sum to $1$ over $z$. This gives the first bound, and the second follows from it by the
Cauchy--Schwarz inequality.

For the last assertion, the output distribution with $R$ is fixed, so its expected mass
on $B$ is at most $\sum_y\Pr_R[y]\Pr[y\in B]\le\rho$, where $\Pr_R[y]$ denotes the
probability of output $y$ with $R$. Apply both parts of~\eqref{eq:proj} to the projector
onto outputs in $B$ for each realization of $(X,B)$ and average.
\end{proof}

The second tool is a consequence of the bounded-differences inequality of
McDiarmid~\cite{McDiarmid1989}: if $X_1,\dots,X_r$ are independent and $f$ changes by at most $1$
when one coordinate changes, then $\Pr[f-\E f\ge\theta]\le e^{-2\theta^2/r}$ and
$\Pr[f-\E f\le-\theta]\le e^{-2\theta^2/r}$ for every $\theta>0$. The \emph{Hamming distance} of two
tuples is the number of coordinates in which they differ. We use the inequality in the following
form: if every outcome in a set $G_0$ is far, in Hamming distance, from every outcome in a set
$G_1$, then one of the two sets has small probability. In Sections~\ref{sec:merge}
and~\ref{sec:window}, $G_b$ is the set of random choices for which the bit $b$ fails a required
property (Lemma~\ref{lem:prefbit} and the proof of Theorem~\ref{thm:query}\ref{it:q-lower}), and
the following lemma yields a bit that has the property with high probability.

\begin{lemma}[Two far sets]\label{lem:farsets}
Let $X_1,\dots,X_r$ be independent random variables with values in a finite set $\Omega$, let $\Delta\ge0$, and let
$G_0,G_1\subseteq\Omega^r$ be such that every element of $G_0$ has Hamming distance greater than
$\Delta$ from every element of $G_1$. Then
\[
  \min\bigl\{\Pr[(X_1,\dots,X_r)\in G_0],\ \Pr[(X_1,\dots,X_r)\in G_1]\bigr\}\le e^{-\Delta^2/(2r)} .
\]
\end{lemma}

\begin{proof}
If $G_0$ is empty there is nothing to prove. Otherwise let $f(x)$ be the least Hamming distance
from $x$ to an element of $G_0$; it changes by at most $1$ when one coordinate changes. If
$\E f\ge\Delta/2$, then membership in $G_0$ forces $f=0\le\E f-\Delta/2$, which has probability at
most $e^{-\Delta^2/(2r)}$. If $\E f<\Delta/2$, then membership in $G_1$ forces
$f>\Delta>\E f+\Delta/2$, which has probability at most $e^{-\Delta^2/(2r)}$.
\end{proof}

%% file: sec-log.tex
\section{Logarithmically many solutions}\label{sec:log}

This section proves Theorem~\ref{thm:log}. Throughout, $R$ is a total search problem, $p$ is a
polynomial bounding the length of its solutions, and $K=K(n)\ge1$ is a polynomial-time computable
bound with $K(n)=O(\log n)$ such that every input of length $n$ has at most $K(n)$ solutions.
Under the hypothesis of the theorem we may take $K(n)\coloneqq c\ceil{\log(n+2)}$ for a sufficiently
large positive integer $c$. This also covers $n=0$. We
assume $\Qp$ and describe a deterministic polynomial-time algorithm that solves $R$.

\subsection{From selected bits to two coding problems}

Fix an input $x$ and write $S\coloneqq\Sol_R(x)$. Any efficiently computable bit $\beta(y)$ of a
solution $y$ yields a total binary transducer: guess $y$, check $(x,y)\in R$, and write $\beta(y)$.
A selector then returns $\beta(y)$ for \emph{some} $y\in S$, and for another bit $\beta'$ it may
choose another solution. If we ask for many bits $\beta_\omega$, indexed by a parameter $\omega$,
the answers form a $\pm1$-valued function $F(\omega)$, and all we know is that at each point $F$ agrees with
one of the $\abs{S}$ functions $\chi_y(\omega)\coloneqq(-1)^{\beta_\omega(y)}$. For arbitrary bit questions this guarantees agreement with a single $\chi_y$ on only a $1/\abs{S}$ fraction of the points. A fair random sign agrees with any fixed sign with probability $1/2$. The first idea is that, for the codes used below, $F$ nevertheless has
\emph{correlation} at least $2^{1-\abs{S}}$ with the product of an odd number of the functions
$\chi_y$ (Lemma~\ref{lem:odd}); this is noticeable when $\abs{S}=O(\log n)$. This turns the search for a solution into two coding problems. The bits
$\beta_\omega$ must form a code in which a word can be found deterministically and in polynomial
time from a $\pm1$-valued function that is only slightly correlated with it; a Reed--Solomon code over a field of polynomial size,
concatenated with the Hadamard code formed by the characters of that field, has this property (Lemma~\ref{lem:listrec}). And
since the word we find is a sum of several codewords, the encoding must allow us to separate a sum
into its terms; encoding a solution, read as an element of a field with more than $2^{p(n)}$ elements, by its
first $2K$ powers does this
(Lemma~\ref{lem:moments}). Finally every candidate is tested against $R$, which is where
checkability enters. We begin with the correlation.

\begin{lemma}\label{lem:odd}
Let $\Omega$ be a finite set with the uniform distribution, let $S$ be a nonempty finite set, and
let $F$ and $\chi_y$, for $y\in S$, be functions from $\Omega$ to $\pmone$ such that for every
$\omega\in\Omega$ there is $y\in S$ with $F(\omega)=\chi_y(\omega)$. For $T\subseteq S$ put
$\chi_T\coloneqq\prod_{y\in T}\chi_y$. If $\E[\chi_T]\ge0$ for every $T$ of even size, then
\[
  \E[F\chi_T]\ge2^{1-\abs{S}}\qquad\text{for some $T\subseteq S$ of odd size.}
\]
\end{lemma}

\begin{proof}
At every point one factor of $\prod_{y\in S}(1-F\chi_y)$ vanishes, so the product is identically
zero. Expanding it and using $F^2=1$ gives
\[
  \sum_{\abs{T}\text{ odd}}F\chi_T\;=\;\sum_{\abs{T}\text{ even}}\chi_T .
\]
The expectation of the right-hand side is at least $\E[\chi_\emptyset]=1$, and there are
$2^{\abs{S}-1}$ sets of odd size.
\end{proof}

\subsection{Fields and two decoding algorithms}

\begin{lemma}\label{lem:fields}
For every $i\ge0$ one can construct, in time polynomial in $2^i$, a field $\mathbb{K}_i$ with
$2^{2^i}$ elements whose elements are the bit strings of length $2^i$ and whose addition is the
bitwise sum modulo~$2$, together with algorithms that multiply and invert in time polynomial in
$2^i$.
\end{lemma}

\begin{proof}
Put $\mathbb{K}_0\coloneqq\F_2$. Given $\mathbb{K}_i$, the absolute trace
$c\mapsto\sum_{r<2^i}c^{2^r}$ is an $\F_2$-linear map from $\mathbb{K}_i$ onto $\F_2$, so some
string $a_i$ with a single nonzero bit has trace $1$, and it is found by computing $2^i$ traces.
The polynomial $X^2+X+a_i$ has no root in $\mathbb{K}_i$: a root $c$ would give
$a_i=c^2+c$, whose trace is $0$. Hence
$\mathbb{K}_{i+1}\coloneqq\mathbb{K}_i[X]/(X^2+X+a_i)$ is a field, and its elements are pairs of
elements of $\mathbb{K}_i$, that is, bit strings of length $2^{i+1}$ with bitwise addition.
Multiplication and inversion in $\mathbb{K}_{i+1}$ reduce to a bounded number of operations in
$\mathbb{K}_i$ and one inversion in $\mathbb{K}_i$.
\end{proof}

For an element $b$ of a field $\F$ of characteristic two we write $\Tr(b)\in\F_2$ for its absolute
trace. The maps $t\mapsto(-1)^{\Tr(tb)}$, for $b\in\F$, are the $\abs{\F}$ distinct characters of
the additive group of $\F$; they are orthonormal with respect to the uniform distribution on $\F$.

The next lemma is the first decoding step. Its proof combines the interpolation method of
Sudan~\cite{Sudan1997}, which builds on the work of Ar, Lipton, Rubinfeld and Sudan on
reconstruction from mixed data~\cite{ArLiptonRubinfeldSudan1998}, with the root-finding procedure
of Roth and Ruckenstein~\cite{RothRuckenstein2000}. List decoding of a Reed--Solomon code that is
concatenated with a Hadamard code, which is the code used here, was studied by Guruswami and
Sudan~\cite{GuruswamiSudan2000}. Sudan's polynomial reconstruction algorithm also underlies
Sivakumar's result on membership comparability~\cite{Sivakumar1999}. He showed that
$O(\log n)$-membership comparability of satisfiability yields a polynomial-time
algorithm for deciding satisfiability on formulas with at most one satisfying
assignment. Here a single input can have several solutions and different
answers can refer to different solutions.

\begin{lemma}[List recovery]\label{lem:listrec}
Let $\F$ be a field with $q$ elements, let $D,\Lambda\ge1$ be integers and $0<\alpha\le1$, and
suppose that
\begin{equation}\label{eq:qcond}
  q>4D\Lambda/\alpha^2 .
\end{equation}
For each $a\in\F$ let $\mathcal{L}_a\subseteq\F$ be a set with at most $\Lambda$ elements. Then
there are fewer than $q$ polynomials $f\in\F[X]$ of degree less than $D$ such that
$f(a)\in\mathcal{L}_a$ for at least $\alpha q$ elements $a$, and all of them can be listed by a
deterministic algorithm with a number of field operations polynomial in $q$.
\end{lemma}

\begin{proof}
Put $h\coloneqq\ceil{\alpha q}$ and let $\mathcal M$ consist of the monomials $X^iY^j$ with
$0\le i<h/2$ and $0\le j<h/(2D)$. For $Q\ne0$ write $Q^\circ$ for $Q$ divided by the
largest power of $X$ that divides it. Algorithm~\ref{alg:list} recovers one coefficient
at a time. Each pair $(f,Q)$ stores the partial polynomial $f$ and an equation for the rest.

\begin{algorithm}[H]
\caption{List recovery by successive coefficients}\label{alg:list}
\Input{sets $\mathcal L_a\subseteq\F$ for $a\in\F$ and parameters $D,\Lambda,\alpha$ as in Lemma~\ref{lem:listrec}}
\Output{all $f\in\F[X]$ of degree $<D$ with $f(a)\in\mathcal L_a$ for at least $h=\ceil{\alpha q}$ elements $a$}
find $0\ne P\in\operatorname{span}_{\F}\mathcal M$ with $P(a,b)=0$ for all $a\in\F$, $b\in\mathcal L_a$\;
$\mathcal B\gets\{(0,P^\circ)\}$\;
\For{$i=0,\ldots,D-1$}{
  $\mathcal B'\gets\emptyset$\;
  \ForEach{$(f,Q)\in\mathcal B$}{
    \ForEach{$b\in\F$ with $Q(0,b)=0$}{
      add $\bigl(f+bX^i,(Q(X,b+XY))^\circ\bigr)$ to $\mathcal B'$\;
    }
  }
  $\mathcal B\gets\mathcal B'$\;
}
\Return $\{f:(f,Q)\in\mathcal B\text{ for some }Q,\ P(X,f(X))=0,\ \abs{\{a:f(a)\in\mathcal L_a\}}\ge h\}$\;
\end{algorithm}

By~\eqref{eq:qcond} there are $\abs{\mathcal M}\ge h^2/(4D)>q\Lambda$ unknowns
and at most $q\Lambda$ homogeneous linear equations. Gaussian elimination thus gives $P\ne0$.
For every $f$ in the lemma, $P(X,f(X))$ has degree less than $h/2+(D-1)h/(2D)<h$
and at least $h$ roots. It vanishes identically, so $Y-f(X)$ divides $P$.
There are thus at most $\deg_YP<q$ such polynomials.

Put $P_0=P^\circ$. The constant coefficient $b$ of any such $f$ is a root of the
nonzero polynomial $P_0(0,Y)$. For $f=b+Xf_1$ and $P_1=(P_0(X,b+XY))^\circ$,
we have $P_0(X,f(X))=0$ exactly when $P_1(X,f_1(X))=0$. Trying all field elements
at each branch therefore retains every required polynomial through all $D$ rounds.
The final test discards all others.

To bound the number of branches, write $P_0(X,b+Y)=\sum_{i,j}c_{ij}X^iY^j$. Since $b$ is a
root of multiplicity $r$ of $P_0(0,Y)$, we have $c_{0j}=0$ for $j<r$ and $c_{0r}\ne0$. In
$P_0(X,b+XY)=\sum_{i,j}c_{ij}X^{i+j}Y^j$ the largest power of $X$ that can be divided out is
therefore $X^{r'}$ for some $r'\le r$, and $P_1(0,Y)=\sum_{i+j=r'}c_{ij}Y^j$ has degree at most
$r$. Since the sum of the root multiplicities is at most $\deg_Y P_0(0,Y)$, the sum
of these degrees over all branches cannot increase from one round to the next.
Thus each round has at most $\deg_YP$ branches. Each substitution raises the degree
in $X$ by at most $\deg_YP$, so the number of field operations is polynomial in $q$.
\end{proof}

The second decoding step separates a sum of codewords into its terms. Let
$\mathbb{K}\coloneqq\mathbb{K}_i$ be a field from Lemma~\ref{lem:fields} and put $\mu\coloneqq2^i$, so
that the elements of $\mathbb{K}$ are bit strings of length~$\mu$. For $c\in\mathbb{K}$ let the
\emph{power vector} $v(c)\in\F_2^{\,2K\mu}$ be the concatenation of the bit strings
$c^0,c^1,\dots,c^{2K-1}$. A sum of at most $K$ distinct such
vectors consists of the first $2K$ power sums of the elements involved, and the elements can be
recovered from it as in the decoding of BCH codes~\cite{Peterson1960,GorensteinZierler1961}, with
the roots of the locator polynomial separated by traces as in Berlekamp's factoring
algorithm~\cite{Berlekamp1970}.

\begin{lemma}\label{lem:moments}
There is a deterministic algorithm that, given $\sigma\in\F_2^{2K\mu}$, computes in time polynomial
in $K\mu$ a set $\Gamma(\sigma)\subseteq\mathbb{K}$ with at most $K$ elements such that
$\Gamma(\sigma)=T$ whenever $T\subseteq\mathbb{K}$ has between $1$ and $K$ elements and
$\sigma=\sum_{c\in T}v(c)$.
\end{lemma}

\begin{proof}
Read $\sigma$ as $s_0,\ldots,s_{2K-1}\in\mathbb K$ and form the matrix
$H=(s_{i+j})_{0\le i<K,\,0\le j\le K}$.
Find a monic polynomial $g$ of least degree whose coefficient vector, padded to length $K+1$,
lies in $\ker H$. Gaussian elimination gives it from the first column in the span of its predecessors.
Such a column exists since $H$ has more columns than rows.

If $\sigma=\sum_{c\in T}v(c)$ as in the lemma, then for any polynomial $f$ of degree at most $K$
with coefficient vector $b$,
\[
  Hb=\left(\sum_{c\in T}c^i f(c)\right)_{0\le i<K}.
\]
The columns $(c^i)_{0\le i<K}$ for $c\in T$ are independent by the Vandermonde determinant.
Thus $Hb=0$ exactly when $f$ vanishes on $T$, and $g=\prod_{c\in T}(X-c)$.

Start with $g$, discarding constants throughout. For each $\beta$ in the bit basis of $\mathbb K$,
split each current factor $f$ into $\gcd(f,\theta)$ and the complementary quotient,
where $\theta=\sum_{r<\mu}(\beta X)^{2^r}\bmod f$ is computed by repeated squaring.
Return the roots of the resulting linear factors. This takes polynomial time in $K\mu$ and gives
at most $\deg g\le K$ elements on every input. In the case above, the split tests $\Tr(\beta c)=0$
at each root $c$. The trace pairing is nondegenerate, so some basis element separates any two
distinct roots. All factors are then linear, giving exactly $T$.
\end{proof}

\subsection{The algorithm}

\begin{proof}[Proof of Theorem~\ref{thm:log}]
On an input $x$ of length $n$ put $K\coloneqq K(n)$ and $\eps\coloneqq2^{1-K}$. Let
$\mathbb{K}$ be the field of Lemma~\ref{lem:fields} with $\mu$ the least power of two greater than
$p(n)$, and let $\iota$ map a string $y$ of length at most $p(n)$ to the element $y10\cdots0$ of
$\mathbb{K}$; this map is injective. Put $D\coloneqq2K\mu$, and let $\F$ be the smallest field of
Lemma~\ref{lem:fields} with more than $64D/\eps^4$ elements; its size $q$ is at most
$(64D/\eps^4)^2$, which is polynomial in $n$ because $K=O(\log n)$. For $v\in\F_2^D$ let
$p_v\coloneqq\sum_{i<D}v_iX^i\in\F[X]$.

Consider the transducer that, on input $(x,a,t)$ with $a,t\in\F$, guesses a string $y$, checks that
$(x,y)\in R$, and writes the bit $\Tr\bigl(t\,p_{v(\iota(y))}(a)\bigr)$; on all other inputs
it writes~$0$. It is total and binary, so by $\Qp$ it has a polynomial-time computable
selector $B$. Algorithm~\ref{alg:log} uses $B$ to find a solution of $x$.

\begin{algorithm}[H]
\caption{Finding a solution when $K=O(\log n)$}\label{alg:log}
\Input{an instance $x$ of $R$ and access to the selector $B$ defined above}
\Output{a string $y$ with $(x,y)\in R$}
\ForEach{$a\in\F$}{
  set $F(a,t)\gets(-1)^{B(x,a,t)}$ for every $t\in\F$\;
  $\mathcal L_a\gets\{b\in\F:\E_t[F(a,t)(-1)^{\Tr(tb)}]\ge\eps/2\}$\;
}
apply Algorithm~\ref{alg:list} to $(\mathcal L_a)_{a\in\F}$ with $D=2K\mu$, $\Lambda=4/\eps^2$ and $\alpha=\eps/2$\;
\ForEach{listed polynomial with coefficients in $\F_2$}{
  read its coefficient vector as $\sigma\in\F_2^D$, padding with zeros\;
  compute $\Gamma(\sigma)$ by Lemma~\ref{lem:moments}\;
  \ForEach{$c\in\Gamma(\sigma)$ in the image of $\iota$}{
    $y\gets\iota^{-1}(c)$\;
    \If{$(x,y)\in R$}{
      \Return $y$\;
    }
  }
}
\end{algorithm}

For $y\in S\coloneqq\Sol_R(x)$ let $\chi_y(a,t)\coloneqq(-1)^{\Tr(t\,p_{v(\iota(y))}(a))}$. At every
point, $F$ agrees with some $\chi_y$. Since $v\mapsto p_v$ is $\F_2$-linear, the product $\chi_T$
over a set $T\subseteq S$ is $(-1)^{\Tr(t\,p_{v_T}(a))}$ with $v_T\coloneqq\sum_{y\in T}v(\iota(y))$,
and its mean over $t$ is $1$ if $p_{v_T}(a)=0$ and $0$ otherwise. Hence $\E[\chi_T]\ge0$ for every
$T$, and Lemma~\ref{lem:odd} gives a set $T\subseteq S$ of odd size with
$\E_{a,t}[F\chi_T]\ge2^{1-\abs{S}}\ge\eps$.

For fixed $a$ the squared correlations in Algorithm~\ref{alg:log} sum to $1$ over $b\in\F$
by orthonormality, so $\abs{\mathcal{L}_a}\le4/\eps^2$. For $b=p_{v_T}(a)$ the correlation
is at most $1$ and has mean at least $\eps$ over $a$. Thus $p_{v_T}(a)\in\mathcal L_a$
for at least $\eps q/2$ elements $a$. Condition~\eqref{eq:qcond} holds with $\Lambda=4/\eps^2$
and $\alpha=\eps/2$, so by Lemma~\ref{lem:listrec} the list contains $p_{v_T}$ and has size below $q$.

The coefficients of $p_{v_T}$ give $\sigma=v_T$. Since $1\le\abs T\le K$ and $\iota$ is
injective, Lemma~\ref{lem:moments} gives $\Gamma(v_T)=\{\iota(y):y\in T\}$.
Thus a solution passes the final test. All steps take time polynomial in $n$.
\end{proof}

\begin{remark}\label{rem:logrel}
The proof relativizes: if $\Qp$ holds relative to an oracle $A$, then every search problem that is
total relative to $A$ and has $O(\log n)$ solutions per input is solved by a function computable in
polynomial time with oracle~$A$.
\end{remark}

%% file: sec-oracle.tex
\section{The oracle: layout, services and schedule}\label{sec:oracle}

This section reduces Theorem~\ref{thm:oracle} to two finite extension lemmas,
Lemmas~\ref{lem:fel-sol} and~\ref{lem:fel-lab}, which are statements about finite tables and are
proved in
Sections~\ref{sec:cert}--\ref{sec:labels}.

\subsection{The idea of the construction}

The oracle makes selection easy by storing the answers. Every question that a selector may have to
answer, namely a service (a pair of verifiers with a bound on their size,
Definition~\ref{def:service}) together with an input, is assigned an address, its
\emph{code}, and the oracle bit at the code is the selected bit. A selector then only has to
compute the code and read the bit. The search problems live in a different part of the oracle: a
\emph{row} is a block of addresses, and the solutions are the names of the addresses of a row that
belong to the oracle.

The difficulty is that the stored answers must be correct, and correctness of an answer depends on
the oracle: the verifiers of a question may query rows, and they may query the stored answers of
other questions. A search algorithm can read all of this, so the stored answers must be chosen in
such a way that, taken together, they reveal almost nothing about the solutions. We make every
question's own queries too short to reach its own code, so that the answers can be fixed in order
of increasing length. The oracle is then built by a priority argument that treats one search
algorithm and one row at a time. Its combinatorial core is a finite extension lemma: a new
row, and all answers within reach of the algorithm, can be filled in so that the algorithm is defeated.

When a search algorithm is to be defeated, one of two cases occurs. In the first case the part of
the oracle that is still free can be filled in so that some service whose stored answers
are being kept correct violates its promise at one of its inputs by a fixed margin: for both
verifiers, the acceptance probability of every witness for this input stays below a constant
smaller than $2/3$. The construction then fills the oracle in this way. Selection is not required for such a service, and
its stored answers are no longer kept correct. In the second case no such filling exists, and
this is the case in which the finite extension lemmas are needed. Services and
\emph{jobs} are arranged in one list. A job targets one search algorithm at a length
where a size threshold is met. Each algorithm is paired with each row or label-row family at arbitrarily large thresholds. While a job is being carried out,
only the stored answers of the services that precede it in the list are kept correct, and the
construction acts on behalf of each job only finitely often. Since only finitely many jobs precede
a given service in the list, the stored answers of every service that keeps its promise are correct
from some stage on. A selector can use the stored answers and hard-wire the correct bits for the
finitely many exceptional inputs.

This architecture is that of the oracle of Egidy, Gla{\ss}er and
Pleyer~\cite{EgidyGlasserPleyer2026}: codes store the selected bits and lie beyond the reach of the
computations they describe, the search spaces, here the rows, always contain a marked name, and the
diagonalization treats one search algorithm at a time. Codes that represent computations, and graphs of
dependencies between them, were used before in oracle constructions, for instance by Ehrmanntraut,
Egidy and Gla{\ss}er~\cite{EhrmanntrautEgidyGlasser2022} for an oracle relative to which
$\cP=\NP\cap\coNP$. Three further devices are adapted from the construction of Egidy, Gla{\ss}er
and Pleyer: the notion of a safe frame, with the rule that a service whose stored
answers cannot be kept correct is made to violate its promise once and for all
(Definition~\ref{def:frame} and Section~\ref{sec:schedule}); the bookkeeping of the
addresses on which a stored answer depends, which is done there by graphs of dependencies and
here by the masses of Section~\ref{sec:merge}; and the observation that two requirements which
force opposite values of a stored bit can be combined into a contradiction, which we use for
labels in Section~\ref{sec:labels}. The requirements on the finite extension lemmas are different here.
The verifiers and the search algorithms are quantum.
For families satisfying the growth assumptions of Theorem~\ref{thm:oracle}, consider
the lengths at which a given algorithm's jobs finish. At sufficiently large thresholds,
success on rows must be exponentially unlikely in the number of marked names allowed
in the row. For labels the probability must eventually fall below any prescribed
positive constant. The finite extension lemmas are accordingly proved by other means, in
Sections~\ref{sec:cert}--\ref{sec:labels}.

\subsection{Layout}

Addresses are divided into three kinds according to their first two bits.

\begin{itemize}[leftmargin=2em]
\item \emph{Row addresses.} For $n,s\ge1$ and a \emph{name} $y\in\bits^s$ let
  $\rho_{n,s}(y)\coloneqq 00\,1^n\,0\,1^s\,0\,y$. These addresses have length $n+2s+4$. For a table
  or oracle $R$, the \emph{row} $(n,s)$ of $R$ is
  $\row_{n,s}(R)\coloneqq\{y\in\bits^s:R(\rho_{n,s}(y))=1\}$, and its elements are the \emph{marked}
  names.
\item \emph{Label addresses.} For $n,m\ge1$, a \emph{colour} $c\in[m]$ and $y\in\bits^n$ let
  $\rho'_{n,m}(c,y)\coloneqq 01\,1^n\,0\,1^m\,0\,1^c0^{m-c}\,y$. These addresses have length
  $2n+2m+4$. An address $\rho'_{n,m}(c,y)$ is \emph{marked} in $R$ if $R(\rho'_{n,m}(c,y))=1$, and a colour
  $c$ is \emph{occupied} in the \emph{label row} $(n,m)$ of $R$ if some address $\rho'_{n,m}(c,y)$
  is marked.
\item \emph{Codes.} These are certain strings that begin with $1$; they are defined in
  Section~\ref{sec:services}.
\end{itemize}

\begin{definition}\label{def:wellformed}
A table or oracle $R$ is \emph{well formed} if every row $(n,s)$ whose addresses lie in the domain of
$R$ has at least one and at most $s$ marked names, every label row whose addresses lie in the domain
has an occupied colour, and $R$ is $0$ at every string that is neither a row address, nor a label
address, nor a code.
\end{definition}

The \emph{content} of a row or label row in $R$ is the set of its addresses at which $R$ is $1$.
The \emph{default} content of a row $(n,s)$ is $\{\rho_{n,s}(0^s)\}$, so that $0^s$ is its single
marked name, and the default content of a label row $(n,m)$ is $\{\rho'_{n,m}(1,0^n)\}$.

Relative to a well-formed oracle $A$, every polynomial-time computable, polynomially bounded
function $s\colon\N\to\N$ with $s\ge1$ defines a total search problem
\begin{equation}\label{eq:Rs}
  R_s^A\coloneqq\bigl\{(x,y):\ \abs{x}\ge1\text{ and }y\in\row_{\abs{x},\,s(\abs{x})}(A)\bigr\}
  \cup\{(\epsilon,\epsilon)\},
\end{equation}
where $\epsilon$ is the empty string. An input of length $n\ge1$ has at least one and at most $s(n)$
solutions, all of length $s(n)$, and a solution is checked with one query.

Similarly, every polynomial-time computable $f\colon\N\to\N$ with $f\ge1$ defines a transducer
$N_f^A$. Put
\begin{equation}\label{eq:mf}
  m_f(n)\coloneqq\min\bigl\{f(n),\ \max\{1,\floor{\log\log(n+4)}\}\bigr\}.
\end{equation}
On the empty input the transducer writes $1$. On an input of length $n\ge1$ it guesses a colour
$c\in[m_f(n)]$ and a string $y\in\bits^n$, accepts if $\rho'_{n,m_f(n)}(c,y)\in A$, and writes
$c$. Relative to a well-formed
oracle it is total, and it has at most $f(n)$ values on inputs of length~$n$. Because of the cap
in~\eqref{eq:mf}, the addresses of the label row have length $O(n)$ however large $f(n)$ is, and
the transducer of Theorem~\ref{thm:oracle}\ref{it:i-lab} has at most
$\max\{1,\floor{\log\log(n+4)}\}$ values, far fewer than the logarithmic number of solutions that
Theorem~\ref{thm:log} allows.

\subsection{Services, codes and legal bits}\label{sec:services}

\begin{definition}\label{def:service}
A \emph{service} is a triple $e=(V^0,V^1,t_e)$ consisting of two polynomial-time quantum verifiers
and a polynomial $t_e$. If, on an input of length $n$, the circuit of one of the verifiers has more
than $t_e(n)$ gates, it is replaced by a circuit that rejects; thus on inputs of length $n$ both
circuits of a service have at most $t_e(n)$ gates.
For a table or oracle $R$ we write $\lambda_b(e,x;R)\coloneqq\lambda_{V^b}(x;R)$. The service is
\emph{genuine} for an oracle $A$, or keeps its promise, if $\max_b\lambda_b(e,x;A)\ge2/3$ for every input~$x$.
\end{definition}

Recall that a circuit with at most $t$ gates queries only addresses of length at most $t$. We
fix a computable enumeration of all services and a prefix-free encoding $\langle e,x\rangle$
of each service and input. For instance, double each bit of the binary service index and of $x$,
ending each string with the pair $01$. The encoding is injective, computable in polynomial time
in $\abs{x}$ for fixed $e$, and effectively decodable.

\begin{definition}\label{def:code}
Let $e$ be a service and $x$ an input, and put $t\coloneqq t_e(\abs{x})$ and
$u\coloneqq1+\abs{\langle e,x\rangle}$. The \emph{code} of $(e,x)$ is
\[
  \code(e,x)\coloneqq1\,\langle e,x\rangle\,0^{\ell-u},\qquad\text{of length }\ell\coloneqq(u+t+2)^2 .
\]
\end{definition}

Distinct pairs have distinct codes. The essential feature is that the verifiers of $(e,x)$ query
only addresses of length at most $t<\sqrt{\ell}$: the correctness of the bit stored at a code of
length $\ell$ depends only on the oracle at lengths below $\sqrt{\ell}$.

For any rational $r$ we can decide whether $\lambda_b(e,x;R)<r$ using only $R$ through
length $t_e(\abs{x})$. The acceptance matrix $D$ on the witness space has entries in the
fixed number field generated by the gate entries and their conjugates. By Sylvester's criterion,
$\lambda_b(e,x;R)<r$ exactly when all leading principal minors of $rI-D$ are positive.
These determinants are real. We can test equality to zero by exact field arithmetic
and determine the sign of any nonzero value by successive approximation.
This finite computation need not be efficient.

\begin{definition}\label{def:legal}
Let $R$ be an oracle or a table through a length of at least $t_e(\abs{x})$. The service $e$
\emph{fails} at
$x$ with respect to $R$ if $\max_b\lambda_b(e,x;R)<5/8$. The set of \emph{legal bits} is
\[
  \Legal(e,x;R)\coloneqq\{b\in\bits:\lambda_b(e,x;R)\ge9/16\}.
\]
A table or oracle $R$ whose domain contains $\code(e,x)$ \emph{respects} $e$ at $x$ if $e$ fails at
$x$ with respect to $R$ or $R(\code(e,x))\in\Legal(e,x;R)$.
\end{definition}

Section~\ref{sec:cert} uses the gap between $5/8$ and $9/16$.
The thresholds also give the following two consequences.

\begin{lemma}\label{lem:genuine}
If $\max_b\lambda_b(e,x;A)\ge2/3$, then $e$ does not fail at $x$ with respect to $A$. If
$b\in\Legal(e,x;A)$, then $\lambda_b(e,x;A)>1/2$.
\end{lemma}

\subsection{The oracle theorem}

\begin{theorem}\label{thm:oracle-formal}
There is a computable well-formed oracle $A$ with the following properties.
\begin{enumerate}[label=\textup{(\alph*)},leftmargin=2.2em]
\item\label{it:sel} Every service that is genuine for $A$ is respected by $A$ at all but finitely
  many inputs.
\item\label{it:sol} Let $s\colon\N\to\N$ be polynomial-time computable and polynomially bounded
  with $s\ge1$ and $s(n)/\log n$ unbounded, and let $M$ be a polynomial-time quantum algorithm. Then
  there are a constant $c>0$ and an infinite set of lengths $n$, along which $s(n)/\log n$ tends
  to infinity, such that
  \[
     \Pr\bigl[M^A(1^n)\in\row_{n,s(n)}(A)\bigr]\le2^{-c\,s(n)} .
  \]
\item\label{it:lab} Let $f\colon\N\to\N$ be polynomial-time computable and unbounded with $f\ge1$,
  let $M$ be a polynomial-time quantum algorithm, and let $\delta>0$. Then for infinitely many $n$
  the probability that $M^A(1^n)$ outputs a colour that is occupied in the label row
  $(n,m_f(n))$ of $A$ is less than~$\delta$.
\end{enumerate}
\end{theorem}

\begin{proof}[Proof of Theorem~\ref{thm:oracle} from Theorem~\ref{thm:oracle-formal}]
Let $A$ be the oracle of Theorem~\ref{thm:oracle-formal}.

\emph{Selection.} Let $V^0,V^1$ be polynomial-time quantum verifiers with
$\max_b\lambda_{V^b}(x;A)\ge2/3$ for all $x$. Together with a common polynomial bound on their
sizes they form a service $e$ that is genuine for $A$. By~\ref{it:sel} there is a length $u$ such
that $A$ respects $e$ at every $x$ whose code is longer than $u$, and by Lemma~\ref{lem:genuine}
the service does not fail at any $x$. Consider the machine that, on input $x$, computes
$\code(e,x)$, outputs $A(\code(e,x))$ if the code is longer than $u$, and otherwise outputs a
hard-wired bit $b$ with $\lambda_b(e,x;A)\ge2/3$. It runs in polynomial time with oracle $A$, and by
Lemma~\ref{lem:genuine} its output $b$ always satisfies $\lambda_{V^b}(x;A)>1/2$.

\emph{Consequences.} A total binary transducer $N$ gives two verifiers, where $V^b$ accepts the
accepting computations of $N$ that write $b$; then $\lambda_{V^b}(x;A)\in\bits$, the maximum over
$b$ is $1$, and a bit $b$ with $\lambda_{V^b}(x;A)>1/2$ is a value of $N$ on $x$. Hence $\Qp$ holds relative to
$A$. Next let $L_0,L_1\in\coQMA^A$ be disjoint, and let $V^b$ be a verifier for the complement of
$L_b$, so that $\lambda_{V^b}(x;A)\ge2/3$ for $x\notin L_b$ and $\lambda_{V^b}(x;A)\le1/3$ for
$x\in L_b$. Every $x$ lies outside $L_0$ or outside $L_1$, so selection applies, and the selected
bit $b$ satisfies $x\notin L_b$. The set of inputs with selected bit $1$ is in $\cP^A$, contains
$L_0$ and is disjoint from $L_1$. Finally, if $L\in\QMA^A\cap\coQMA^A$, then $L$ and its complement
are disjoint languages in $\coQMA^A$ that cover all inputs, so the separating language equals one of
them and $L\in\cP^A$. Together with the inclusions recalled in Section~\ref{sec:prelim} this shows
that the four classes coincide.

\emph{Solutions and labels.} Part~\ref{it:sol} is the statement of Theorem~\ref{thm:oracle} for the
search problem $R^A_s$ of~\eqref{eq:Rs}, and part~\ref{it:lab} is the statement for the transducer
$N^A_f$.
\end{proof}

The selection property strengthens the classical characterization of $\Qp$
by polynomial-time separation of disjoint $\coNP$ languages~\cite{FortnowRogers2002,FennerFortnowNaikRogers2003}.
For total search with quantum verification and its relation to $\QMA\cap\coQMA$,
see Massar and Santha~\cite{MassarSantha2021a,MassarSantha2021b}.
The equality $\cP=\BQP$ alone allows an oracle with $\cP\ne\UP\cap\coUP$,
as Fortnow and Rogers~\cite{FortnowRogers1998} showed. Such an oracle cannot
satisfy $\Qp$. Relative to a random permutation oracle, even
$\NP\cap\coNP\not\subseteq\BQP$ holds almost surely by Bennett, Bernstein,
Brassard and Vazirani~\cite{BennettBernsteinBrassardVazirani1997}.
Here the search lower bounds coexist with the four-way equality proved above.

\begin{remark}\label{rem:bits}
For a string $y$ and an integer $k\ge0$, the \emph{$k$ leading bits} of $y$ are the first $k$ bits
of $y0^k$; a string shorter than $k$ is thus padded with zeros on the right. Let
$b\colon\N\to\N$ be unbounded and computable in polynomial time, with $b(n)\le n$ for all $n$. Apply
part~\ref{it:lab} with $f\coloneqq2^{b}$, and consider the following search problem relative to $A$. For an input of length $n\ge1$, its
solutions are the strings $c'y$ with $y\in\bits^n$ and $\rho'_{n,m_f(n)}(c,y)\in A$ for some
$c\in[m_f(n)]$, where $c'$ is the binary representation of $c-1$ with exactly $b(n)$ digits; the
only solution of the empty input is the empty string.
Such a representation exists because $m_f(n)\le2^{b(n)}$; if $b(n)=0$, then $m_f(n)=1$ and $c'$ is
the empty string.
The problem is total, and the $b(n)$ leading bits of a solution determine an occupied colour. Hence,
for every polynomial-time quantum algorithm with oracle $A$ and every $\delta>0$, there are
infinitely many $n$ for which the algorithm outputs the $b(n)$ leading bits of a solution of $1^n$
with probability less than~$\delta$.

A constant number $k$ of leading bits, by contrast, can be
computed for every total search problem under $\Qp$: the transducer that guesses a solution and
writes its $k$ leading bits is total and has at most $2^k$ values, so
Proposition~\ref{prop:constk} applies. Relative to the oracle of Egidy, Gla{\ss}er and
Pleyer~\cite{EgidyGlasserPleyer2026}, there is a total search problem for which the first
$\log^2n$ bits of a solution cannot be computed by deterministic polynomial-time algorithms, while
constantly many leading bits can be computed for every total search problem; the hardness
statement at the start of this remark replaces $\log^2n$ by every function $b$ as above and
extends the result of Egidy, Gla{\ss}er and Pleyer to quantum algorithms.
\end{remark}

\begin{remark}\label{rem:bounds}
Part~\ref{it:lab} is stated for bounds that are computable in polynomial time. It covers in
addition every bound $f$ for which there is an unbounded polynomial-time computable function $g$
with $1\le g\le f$, because the transducer $N^A_g$ has at most $g(n)\le f(n)$ values. Every
unbounded nondecreasing computable function $f\ge1$ has such a minorant. To see this, fix a machine
that computes $f(0),f(1),f(2),\dots$ one after the other, and let $g(n)\coloneqq f(m)$ for the
largest $m\le n$ such that the machine completes the computation of $f(m)$ within its first $n$
steps, with $g(n)\coloneqq1$ if there is no such $m$. Then $g$ is computable in polynomial time,
$g\le f$ because $f$ is nondecreasing, and $g$ is unbounded because $m$ tends to infinity with $n$.
Unbounded bounds without such a minorant are not covered. Bounded bounds cannot be covered by any
oracle relative to which $\Qp$ holds, since the proof of Proposition~\ref{prop:constk} relativizes. Like every statement about
$A$, part~\ref{it:lab} is an obstruction to relativizing proofs: it does not decide, for any
bound $f$, whether $\Qp$ implies that total transducers with at most $f(n)$ values have
polynomial-time selectors.
\end{remark}

\subsection{Frames and the two finite extension lemmas}

In the construction, a frame records the part of the oracle that has been fixed so far and the
services that are still active above it. If some extension of the frame makes an active
service fail, the construction may take that extension and give the service up, because the
service is then not genuine. The finite extension lemmas below are therefore needed only for
frames in which this is impossible, the safe frames.

\begin{definition}\label{def:frame}
A \emph{frame} is a pair $(R_0,E)$ of a well-formed table $R_0$ through some length $u$ and a finite
set $E$ of services, called \emph{active}. A code $\code(e,x)$ with $e\in E$ that is longer than
$u$ is an \emph{active code}. For $h\ge u$, an \emph{extension of the frame through $h$} is a
well-formed table through $h$ that extends $R_0$ and respects every active service at every active
code of length at most $h$. The frame is \emph{safe through $h$} if no active service fails at an
active code of length at most $h$ with respect to any extension of the frame through~$h$.
\end{definition}

Extensions exist, and a partial one can always be completed.

\begin{lemma}\label{lem:extend}
Let $(R_0,E)$ be a frame through $u$ and let $u\le h'\le h$. Every extension of the frame through
$h'$ is the restriction of an extension through~$h$.
\end{lemma}

\begin{proof}
Add the strings of one further length at a time. Give every new row and label row its default
content. At an active code, store a legal bit if the service does not fail there with respect to the
table built so far, and $0$ otherwise; this is well defined, because the legal bits and the failure
of a service at a code depend only on shorter strings. Store $0$ everywhere else.
\end{proof}

Let $M$ be a polynomial-time quantum algorithm. From the clock of $M$ compute an integer
$a=a(M)\ge2$ such that on every input of length $n\ge1$ the circuit of $M$ has fewer than
$(n+6)^{a}$ gates; here $n+6$ is the least length of a row address $\rho_{n,s}(y)$, and $a\ge2$
ensures that the number $\floor{\log a}$ of bands in Sections~\ref{sec:invariant}
and~\ref{sec:labels} is positive. For a function $s$ as in
Theorem~\ref{thm:oracle-formal}\ref{it:sol} and a function $f$ as in part~\ref{it:lab}, put
\begin{align}
  H_{s,M}(n)&\coloneqq(n+2s(n)+4)^{a},\label{eq:horizon}\\
  H_{f,M}(n)&\coloneqq(2n+2m_f(n)+4)^{a}.\label{eq:horizon-lab}
\end{align}
Both numbers are at least $(n+6)^a$, so a run of $M$ on $1^n$ is determined by the oracle through
these \emph{horizons}. They are powers of the address length of the row, respectively of the
label row, that the run is meant to search.

\begin{lemma}[Finite extension for solutions]\label{lem:fel-sol}
Let $s$ and $M$ be as in Theorem~\ref{thm:oracle-formal}\ref{it:sol}. There are $c>0$ and $n_0$
such that the following holds for every $n\ge n_0$ with $s(n)\ge n_0\log(n+2)$. Let $(R_0,E)$ be a
frame through a length $u<n$ that is safe through $H\coloneqq H_{s,M}(n)$. Then the frame has an
extension $R$ through $H$ with
\[
  \Pr\bigl[M^R(1^n)\in\row_{n,s(n)}(R)\bigr]\le2^{-c\,s(n)} .
\]
\end{lemma}

\begin{lemma}[Finite extension for labels]\label{lem:fel-lab}
Let $f$ and $M$ be as in Theorem~\ref{thm:oracle-formal}\ref{it:lab}, and let $\delta>0$. There is
$n_0$ such that the following holds for every $n\ge n_0$ with $m_f(n)\ge n_0$. Let $(R_0,E)$ be a
frame through a length $u<n$ that is safe through $H\coloneqq H_{f,M}(n)$. Then the frame has an
extension $R$ through $H$ such that the probability that $M^R(1^n)$ outputs a colour that is
occupied in the label row $(n,m_f(n))$ of $R$ is at most~$\delta$.
\end{lemma}

The constants $c$ and $n_0$ do not depend on the frame. This uniformity is what allows one search
algorithm to be defeated at infinitely many lengths with the same exponent, although the set of
active services grows during the construction.

\subsection{The schedule}\label{sec:schedule}

We prove Theorem~\ref{thm:oracle-formal} by a priority argument with finite injury.
The schedule chooses lengths by size alone. At a safe frame we minimize the success probability
over all extensions through the horizon. Whenever the finite extension lemmas apply,
they bound this minimum, so the
schedule need not know their constants.

Besides services, the requirements are \emph{jobs}. Each specifies a quantum algorithm $M$ with
an explicit polynomial clock and an integer $r\ge1$.
\begin{itemize}[leftmargin=2em]
\item A \emph{solution job} $(s,M,r)$ targets lengths $n\ge1$ with $2^{s(n)}\ge(n+2)^r$.
Success means that $M(1^n)$ outputs a marked name in row $(n,s(n))$.
\item A \emph{label job} $(f,M,r)$ targets lengths $n\ge1$ with $m_f(n)\ge r$.
Success means that $M(1^n)$ outputs an occupied colour in label row $(n,m_f(n))$.
\end{itemize}
We specify $s$ by a machine and a constant $k$. On $1^n$ take its output if it halts
within $n^k+k$ steps with a value between $1$ and $n^k+k$, and take $1$ otherwise.
For $f$ use the same convention without the upper bound on the value.

Every $s$ in Theorem~\ref{thm:oracle-formal}\ref{it:sol} and every $f$ in
part~\ref{it:lab} occurs in a job. Fix a computable list $\omega_1,\omega_2,\dots$
of all service and job descriptions, each listed once. Descriptions include clocks
and a tag distinguishing the two job types. We do not test growth or equality of functions.
For a job $\omega_i$ let $H_i(n)$ be the horizon in~\eqref{eq:horizon} or~\eqref{eq:horizon-lab}
according to its type, using the same formula even for functions of bounded growth.

\paragraph{Construction.} We define well-formed tables $A_0\subseteq A_1\subseteq\dotsb$, where
$A_v$ is a table through a length $u_v$, together with a growing finite set of \emph{dead} services
and a growing finite set of \emph{finished} jobs. A service that is not dead is \emph{live}.
Initially $u_0=0$, the table $A_0$ is $0$ at the empty string, and both sets are empty. For a number
$i$ let $E_i$ be the set of services among $\omega_1,\dots,\omega_{i-1}$ that are live at the
beginning of the current stage. Stage $v\ge1$ starts from $A_{v-1}$ and $u\coloneqq u_{v-1}$.

Start with $J=u+1$ and $p=v$.
Visit the unfinished jobs among $\omega_{v-1},\dots,\omega_1$ in this order.
If $\omega_i$ targets any length in $(u,J]$, record the least such $n$ and
set $(J,p)=(H_i(n),i)$, replacing any previous choice.
At the end of the scan every unfinished job $\omega_i$ with $i<p$ has seen the final
$J$, so none targets a length in $(u,J]$.

Set $u_v=J$ and take $A_v$ to be an extension of $(A_{v-1},E_p)$ through $J$.
If $p=v$, no job acts and any such extension will do.
Otherwise only $\omega_p$ acts, at the last recorded length $n$.
\begin{enumerate}[label=\textup{(\roman*)}]
\item If the frame is unsafe through $J$, choose an extension witnessing this.
\item If it is safe, choose an extension minimizing the success probability of $\omega_p$
at $n$, and mark the job finished.
\end{enumerate}
Declare dead every live service that fails with respect to $A_v$ at any of its
codes of length in $(u,J]$.

Extensions exist by Lemma~\ref{lem:extend}. Search the finite set of tables in a fixed order,
breaking ties by that order. Failure and respect are decidable by Definition~\ref{def:legal}.
Success probabilities can likewise be compared exactly by taking differences in the
same number field. For each table we sum the probabilities of the outputs that count
as successes for that table.
Since $H_i(n)\ge n$, we have $u_v>u_{v-1}$, so $A=\bigcup_v A_v$ is computable and well formed.

\paragraph{Finite injury.} A service that is dead fails, with respect to $A$, at one of its codes:
failure at a code depends only on shorter strings, which are not changed after the stage of the
failure. Moreover, when $\omega_i$ acts under~(i), some service in $E_i$ fails, with respect to
$A_v$, at one of its codes of length in $(u_{v-1},u_v]$ and becomes dead. A job $\omega_i$ therefore acts
under~(i) at most $i$ times,
and it acts under~(ii) at most once, since it is finished afterwards. Hence every job acts only
finitely often.

\paragraph{Proof of~\ref{it:sel}.} Let $e=\omega_j$ be genuine for $A$. By Lemma~\ref{lem:genuine}
it never fails with respect to $A$, so it is never dead. Let $v_0>j$ be a stage such that no job
among $\omega_1,\dots,\omega_{j}$ acts at stage $v_0$ or later. At a stage $v\ge v_0$ the table $A_v$ is an extension of the
frame $(A_{v-1},E_p)$ with $p>j$, since either $p=v$ or $\omega_p$ acts at stage~$v$. Thus $e\in E_p$ and $A_v$ respects $e$
at all its codes of length in $(u_{v-1},u_v]$. Thus $A$ respects $e$ at every code longer than
$u_{v_0-1}$.

\paragraph{Proof of~\ref{it:sol} and~\ref{it:lab}.}
Every job $\omega_i$ targeting arbitrarily large lengths becomes finished.
Otherwise take a stage $v_0>i$ from which no job among $\omega_1,\dots,\omega_i$ acts.
Choose a target $n>u_{v_0-1}$ and let $v$ be the stage with $u_{v-1}<n\le u_v$.
Then $p>i$, contradicting the scan property.

For either part, fix the function and algorithm in its statement. Every threshold $r$ gives
arbitrarily large targets, by unboundedness of $s(n)/\log n$ or of $m_f$,
respectively. Write $n_r$ for the length at which the corresponding job finishes.
These lengths are distinct since the stage intervals are disjoint and only one job can finish
per stage. In particular $n_r\to\infty$. At each such length the frame was safe,
and the minimum attained in~(ii) is also the success probability with oracle $A$, since
the horizon fixes both the run and the row.

For solutions, $s(n_r)\ge r\log(n_r+2)$, so $s(n_r)/\log n_r\to\infty$.
Lemma~\ref{lem:fel-sol} bounds the minimum by $2^{-c\,s(n_r)}$ with the same $c>0$
for all sufficiently large $r$.
For labels, $m_f(n_r)\ge r$. Given $\delta>0$, Lemma~\ref{lem:fel-lab} with
$\delta/2$ bounds the minimum by $\delta/2<\delta$ for all sufficiently large $r$. \qed

%% file: sec-cert.tex
\section{Fractional certificates for preserving a legal bit}\label{sec:cert}

The finite extension lemmas require us to change a table below a code, for instance by marking
further names in a row, and to know that a bit which is legal for the old table is still legal
for the new one. This section provides the tool, a fractional certificate for preserving a legal
bit. For a nondeterministic verifier the matter is easy to control: an accepting computation reads
few addresses and remains accepting as long as these are not changed. A quantum verifier may query
many addresses in superposition, and a small set of addresses that certifies its acceptance need
not exist. A weighted form of the certificate always exists. We fix an optimal witness for the old
table and weigh every address by the probability with which the verifier, run on this witness,
queries it. A change of the table that lowers the acceptance probability by a fixed amount must
then touch addresses of total weight at least one. The certificate bounds the decrease of the
acceptance probability but does not exclude it, so a bit that is only just legal for the old table
could be illegal for the new one. To leave room for the decrease we use a decreasing sequence of
thresholds between $5/8$ and $9/16$, the levels defined below, in place of the single threshold
$9/16$ of the legal bits; a bit that meets the threshold of one level for the old table is only
required to meet that of the next level for the new table. The weights are, up to a
common factor, the sums over all queries of the query magnitudes of Bennett, Bernstein, Brassard and
Vazirani~\cite{BennettBernsteinBrassardVazirani1997}, the probabilities $p^R_i(z)$ of
Lemma~\ref{lem:hybrid}; for quantum algorithms, Fortnow and Rogers~\cite{FortnowRogers1998} use the
set of strings of large magnitude in the same role.

Throughout this section $d\ge1$ is a fixed integer. In Section~\ref{sec:invariant} the active
codes are divided into $d$ bands according to their length, and the table is rebuilt once for each
band; each rebuilding may cost one of the following levels. Put
\begin{equation}\label{eq:theta}
  \theta_j\coloneqq\frac58-\frac{j}{16d}\qquad(0\le j\le d),
\end{equation}
so that $\theta_0=5/8$ and $\theta_d=9/16$.

\begin{definition}\label{def:offers}
For a service $e$, an input $x$ and a table $R$ through a length of at least $t_e(\abs{x})$, the
set of \emph{offers at level $j$} is
\[
\cC_j(e,x;R)\coloneqq\{b\in\bits:\lambda_b(e,x;R)\ge\theta_j\}\qquad(0\le j\le d).
\]
\end{definition}

Thus $\cC_0\subseteq\cC_1\subseteq\dots\subseteq\cC_d=\Legal$, and $e$ fails at $x$ with respect to
$R$ exactly when $\cC_0(e,x;R)$ is empty.

\begin{lemma}[Fractional certificates]\label{lem:cert}
Let $e$ be a service and $x$ an input, and put $t=t_e(\abs{x})$.
Let $R$ be a table through a length of at least $t$, let
$1\le j\le d$, and let $b\in\cC_{j-1}(e,x;R)$. Then there are weights $w(z)\ge0$, for
$z\in\bits^{\le t}$, with
\[
\sum_zw(z)\le4t^2(16d)^2,
\]
such that every table $R'$ through a length of at least $t$ satisfies
\begin{equation}\label{eq:cert}
  \ind{b\notin\cC_j(e,x;R')}\;\le\;\sum_{z:\,R(z)\ne R'(z)}w(z).
\end{equation}
\end{lemma}

\begin{proof}
Let $\phi$ be a witness state for which $V^b$ accepts $x$ with probability $\lambda_b(e,x;R)$ when
run with $R$. Consider the circuit of $V^b$ on $x$ with $\phi$ as part of its initial state; it has
$T\le t$ oracle gates. In the notation of Lemma~\ref{lem:hybrid}, put
\[
w(z)\coloneqq4t\,(16d)^2\sum_{i=1}^{T}p^R_i(z).
\]
The weights depend only on $e$, $x$, $b$, $R$ and the choice of $\phi$, and their sum is
$4t(16d)^2\,T\le4t^2(16d)^2$.

Suppose $b\notin\cC_j(e,x;R')$. With the same witness $\phi$, the acceptance probability
falls from at least $\theta_{j-1}$ to at most $\lambda_b(e,x;R')<\theta_j$,
a drop of more than $1/(16d)$. By~\eqref{eq:proj} and~\eqref{eq:hybrid},
\[
  \frac{1}{(16d)^2}<\norm{\psi_R-\psi_{R'}}^2
  \le4T\sum_{i=1}^{T}\ \sum_{z:\,R(z)\ne R'(z)}p^R_i(z)
  \le\frac{1}{(16d)^2}\sum_{z:\,R(z)\ne R'(z)}w(z). \qedhere
\]
\end{proof}

The proof uses one witness, chosen before the table is varied, so one system of weights serves for
every table $R'$.
For a code of length $\ell$ we have $t^2<\ell$, so for all codes of length at most a horizon $H$ the
total weight in Lemma~\ref{lem:cert} is at most
\begin{equation}\label{eq:W}
W\coloneqq4H(16d)^2 .
\end{equation}
This bound is the same for all services. For a verifier that checks an accepting computation of a
nondeterministic machine, the weights can be taken to be the indicator function of the addresses
queried by one accepting computation, and~\eqref{eq:cert} is then the usual certificate argument.

%% file: sec-invariant.tex
\section{Planted sets and the invariant}\label{sec:invariant}

In this section and the next we prove Lemma~\ref{lem:fel-sol}. We fix $s$ and $M$ as in that lemma,
the exponent $a=a(M)$ of~\eqref{eq:horizon}, a length $n$, and a frame $(R_0,E)$ through a length
$u<n$ that is safe through the horizon. We write
\[
  s\coloneqq s(n),\qquad \ell_0\coloneqq n+2s+4,\qquad N\coloneqq2^s,\qquad H\coloneqq\ell_0^{\,a},\qquad
  d\coloneqq\floor{\log a},
\]
and we let $W=4H(16d)^2$ be the bound~\eqref{eq:W} and
\begin{equation}\label{eq:Wstar}
  W_*\coloneqq(1+W)^{d+1};
\end{equation}
the number $W_*$ bounds the total weight of chains of certificates through the $d$ bands defined
below, see~\eqref{eq:mass}. The \emph{row} is the row $(n,s)$, whose addresses have length $\ell_0$, and a \emph{name} is an element
of $\bits^s$. For an active code $z=\code(e,x)$ we write $\cC_j(z;R)$ for
$\cC_j(e,x;R)$. All constants introduced below depend only on $a$ and on the polynomial bound of
$s$; in particular they do not depend on the frame.

\subsection{Reference tables and planted sets}

Choose the marked names as a uniform $k$-set $B$ and fill the active codes by random legal choices
depending on $B$. Each name is marked with probability $k/N$. To bound the success of a search
algorithm by Corollary~\ref{cor:avghybrid}, we fix a \emph{reference} bit at each address and bound
the probability of disagreement at that address over both random choices. The table may differ
from the reference somewhere on every draw. For a row address, the reference bit $0$ gives
error $k/N$. For each code we need a bit that is legal and stored with high probability. For codes
whose verifiers query only the row, such a bit exists once $B$ has many elements, by a
concentration argument. But verifiers also query other codes, whose bits we are in the course of
choosing, and the argument has to be organised by the length of the codes.

The inductive statement must be stronger than agreement with a reference table. In the inductive
step, tables for small marked sets are combined into a table for a larger marked set, and the small
sets overlap. When we condition on one of them, part of each other set is known. We therefore
require that, when an arbitrary small part $P$ of the marked set, the \emph{planted set}, is
prescribed, every address can still be predicted by a procedure that only asks which names belong
to~$P$.

\subsection{Bands and levels}

For $1\le j\le d$, \emph{band} $j$ consists of the active codes $z$ with
$\ell_0^{2^j}\le\abs{z}<\ell_0^{2^{j+1}}$ and $\abs{z}\le H$. Put $h_0\coloneqq\ell_0^2-1$ and
$h_j\coloneqq\min\{\ell_0^{2^{j+1}}-1,H\}$ for $1\le j\le d$, and let $Z_j\coloneqq\bits^{\le h_j}$.
Since $2^{d+1}>a$, we have $h_d=H$, and every active code $z$ with $\ell_0^2\le\abs{z}\le H$ lies in
exactly one band $j$, and then $\abs{z}\le h_j$. The verifiers of a code of length $\ell$ query only addresses shorter than
$\sqrt{\ell}$, a code in band $j$ is shorter than $\ell_0^{2^{j+1}}$, and a code in $Z_0$ is shorter
than $\ell_0^2$; hence
\begin{equation}\label{eq:reach}
  \begin{gathered}
  \text{a code in band $j$ queries only addresses in $Z_{j-1}$, and}\\
  \text{an active code in $Z_0$ does not query the row.}
  \end{gathered}
\end{equation}

\begin{lemma}\label{lem:offers-exist}
Let $R$ be an extension of the frame through a length $h\le H$, and let $z=\code(e,x)$ be an
active code of length at most $H$ with $t_e(\abs{x})\le h$. Then $\cC_0(z;R)\ne\emptyset$.
\end{lemma}

\begin{proof}
By Lemma~\ref{lem:extend}, $R$ is the restriction of an extension through $H$. Since the frame is
safe through $H$, the service $e$ does not fail at $x$ with respect to that extension, and failure
depends only on the strings of length at most $t_e(\abs{x})$, on which the extension agrees
with~$R$.
\end{proof}

\begin{definition}\label{def:level}
Let $B$ be a set of names with $1\le\abs{B}\le s$. The \emph{base table} for $B$ is the table
through $h_0$ that extends $R_0$ and is defined on longer strings, in order of increasing length,
as follows: the row has the marked set $B$; every other row and every label row has its default
content; an active code $z$ receives the least element of $\cC_0(z;\cdot)$ with respect to the
table defined so far; all other strings receive~$0$. For $0\le j\le d$, a \emph{level-$j$ table for
$B$} is a table $R$ through $h_j$ that extends the base table for $B$, has default content in all
rows and label rows whose addresses are longer than $h_0$, is $0$ at all strings longer than $h_0$
that are neither row addresses, nor label addresses, nor active codes, and satisfies
\[
  R(z)\in\cC_j(z;R)\qquad\text{for every active code $z$ of length at most $h_j$ in bands
  $1,\dots,j$.}
\]
\end{definition}

\begin{lemma}\label{lem:level}
The base table is well defined, and outside the row it does not depend on $B$. Every level-$j$
table for $B$ is an extension of the frame through $h_j$.
\end{lemma}

\begin{proof}
The table defined so far is at each step an extension of the frame, because
$\cC_0\subseteq\Legal$; so Lemma~\ref{lem:offers-exist} shows that the required least elements
exist. By~\eqref{eq:reach} the offers at an active code in $Z_0$ do not depend on the row, so by
induction on the length the values outside the row do not depend on $B$. A level-$j$ table is well
formed, because the row has between $1$ and $s$ marked names, and it respects the active services,
because $\cC_j\subseteq\Legal$.
\end{proof}

\subsection{Predictors and the invariant}

\begin{definition}\label{def:predictor}
A \emph{predictor} is a deterministic decision tree whose queries are names and whose leaves
carry bits. For a set $P$ of names, the value $\pi(P)$ of a predictor $\pi$ is the bit at
the leaf that is reached when every query $y$ is answered by $\ind{y\in P}$, and the \emph{trace}
of $\pi$ on $P$ is the set of names queried on the way. The \emph{depth} of $\pi$ is the largest
number of queries on a path.
\end{definition}

If $P\subseteq P^+$ and the trace of $\pi$ on $P$ contains no element of $P^+\setminus P$, then
$\pi$ follows the same path on $P^+$, so $\pi(P^+)=\pi(P)$.

\begin{definition}\label{def:inv}
Let $0\le j\le d$, let $1\le k\le s$ be an integer and let $0<\sigma\le1$, $\eta>0$ and $\kappa\ge0$ be
reals. The statement $\mathrm{Inv}_j(k;\sigma,\eta,\kappa)$ asserts that there are
\begin{itemize}[leftmargin=2em]
\item for every set $B$ of $k$ names, a probability distribution $\cD_j(B)$ on level-$j$ tables
  for~$B$, and
\item for every $z\in Z_j$, a predictor $\pi_{j,z}$ of depth at most $e^{\kappa k}$,
\end{itemize}
such that for every set $P$ of at most $\sigma k$ names and every $z\in Z_j$,
\begin{equation}\label{eq:inv}
  \Pr\bigl[X(z)\ne\pi_{j,z}(P)\bigr]\le e^{-\eta k},
\end{equation}
where $B$ is the union of $P$ and a uniformly random set of $k-\abs{P}$ names outside $P$, and $X$
is drawn from $\cD_j(B)$.
\end{definition}

The predictors and the distributions only have to exist, and the depth of the predictors is the
only bound imposed on them. The depth bounds the number of names that a predictor
queries on one set, and in Section~\ref{sec:heavy} this keeps the number of names that the
predictor of a new code has to query small compared with~$N$. For $P=\emptyset$ the values $\pi_{j,z}(\emptyset)$ form the reference table
of the discussion above.

\begin{lemma}[Base case]\label{lem:base}
If $1\le k\le s$ and $N\ge2ke^{k}$, then $\mathrm{Inv}_0(k;1,1,0)$ holds.
\end{lemma}

\begin{proof}
Let $\cD_0(B)$ be concentrated on the base table for $B$. For a row address $z=\rho_{n,s}(y)$ let
$\pi_{0,z}$ query $y$ and return the answer; for every other $z\in Z_0$ let $\pi_{0,z}$ be the
constant given by Lemma~\ref{lem:level}. Only row addresses can be predicted wrongly, and
$X(\rho_{n,s}(y))\ne\pi_{0,z}(P)$ means that $y\in B\setminus P$, which has probability at most
$k/(N-k)\le e^{-k}$.
\end{proof}

The merging step below is the main technical statement of the paper; it is the inductive step of
the argument and is proved in Section~\ref{sec:merge}.

\begin{lemma}[Merging step]\label{lem:step}
For all $\sigma,\eta\in(0,1]$ and $\kappa\ge0$ there are an integer $C\ge2$ and reals
$\sigma',\eta'\in(0,1]$, $\gamma\in(0,1]$ and $\kappa',D,k_*>0$, depending only on $\sigma$, $\eta$
and $\kappa$, with the following property. Let $1\le j\le d$ and let $k$ be an integer such that
\[
  k\ge k_*,\qquad Ck\le s,\qquad N\ge e^{Dk},\qquad W_*\le e^{\gamma k}.
\]
If $\mathrm{Inv}_{j-1}(k;\sigma,\eta,\kappa)$ holds, then $\mathrm{Inv}_j(Ck;\sigma',\eta',\kappa')$
holds.
\end{lemma}

\begin{proposition}\label{prop:inv}
There are constants $\beta'>0$, $\eta_d>0$ and $n_1$, depending only on $a$ and the polynomial bound
of $s$, such that the following holds if $n\ge n_1$ and $s\ge n_1\log(n+2)$: there is an integer
$k_d$ with $\beta's\le k_d\le s$ such that $\mathrm{Inv}_d(k_d;\sigma_d,\eta_d,\kappa_d)$ holds for
some $\sigma_d\in(0,1]$ and $\kappa_d\ge0$.
\end{proposition}

\begin{proof}
Put $(\sigma_0,\eta_0,\kappa_0)\coloneqq(1,1,0)$, and for $j=1,\dots,d$ let $C_j$, $\sigma_j$,
$\eta_j$, $\gamma_j$, $\kappa_j$, $D_j$ and $k_{*,j}$ be the constants that Lemma~\ref{lem:step}
provides for $(\sigma_{j-1},\eta_{j-1},\kappa_{j-1})$. Put $\Pi_0\coloneqq1$ and $\Pi_j\coloneqq C_1\dotsm C_j$ for $1\le j\le d$. Choose
\[
  \beta\coloneqq\min\Bigl\{\frac{1}{\Pi_d},\ \frac13,\ \min_{1\le j\le d}\frac{\ln2}{D_j\Pi_{j-1}}\Bigr\},
  \qquad k_0\coloneqq\floor{\beta s},\qquad k_j\coloneqq C_jk_{j-1}.
\]
Then $k_d=\Pi_dk_0\le s$ and $N=2^s\ge e^{D_jk_{j-1}}$ for every $j$. Since $s$ is polynomially
bounded, $\ell_0\le(n+2)^{c_1}$ for a constant $c_1$, and therefore $\ln W_*\le c_2\ln(n+2)$ for a
constant $c_2$ that depends only on $a$ and $c_1$. Hence, if $n_1\ge d$ is large enough and
$s\ge n_1\log(n+2)$, then $k_0\ge\beta s/2\ge1$, $k_0\ge k_{*,j}$ and $W_*\le e^{\gamma_jk_0}$ for
all $j$, and $N\ge2k_0e^{k_0}$. As $k_{j-1}\ge k_0$, the conditions $k_0\ge k_{*,j}$ and
$W_*\le e^{\gamma_jk_0}$ hold with $k_{j-1}$ in place of $k_0$ as well. Lemma~\ref{lem:base} gives $\mathrm{Inv}_0(k_0;1,1,0)$, and $d$
applications of Lemma~\ref{lem:step}, the $j$th one with $k=k_{j-1}$, give
$\mathrm{Inv}_d(k_d;\sigma_d,\eta_d,\kappa_d)$. Finally $k_d\ge k_0\ge\beta s/2$, so the
proposition holds with $\beta'\coloneqq\beta/2$.
\end{proof}

\subsection{From the invariant to the search bound}

\begin{proof}[Proof of Lemma~\ref{lem:fel-sol}]
Assume the hypotheses of Proposition~\ref{prop:inv}, and let $\cD_d$ and $\pi_{d,z}$ be as in
$\mathrm{Inv}_d(k_d;\sigma_d,\eta_d,\kappa_d)$. Define the reference table
$R^{\mathrm{ref}}$ through $H$ by $R^{\mathrm{ref}}(z)\coloneqq\pi_{d,z}(\emptyset)$; it need not be
an extension of the frame. Let $B$ be a uniformly random set of $k_d$ names and draw $X$ from
$\cD_d(B)$. By~\eqref{eq:inv} with $P=\emptyset$,
\[
  \Pr\bigl[X(z)\ne R^{\mathrm{ref}}(z)\bigr]\le e^{-\eta_dk_d}\qquad\text{for every }z\in Z_d .
\]
The circuit of $M$ on $1^n$ makes fewer than $H$ queries, all in $Z_d$.
The reference is fixed and each name belongs to $B$ with probability $k_d/N$.
Since $B=\row_{n,s}(X)$, the quadratic bound of Corollary~\ref{cor:avghybrid} gives
\[
  \E\,\Pr\bigl[M^X(1^n)\in\row_{n,s}(X)\bigr]\le\frac{2k_d}{2^{s}}+8H^2e^{-\eta_dk_d},
\]
and some level-$d$ table $X$ achieves at most this value. By Lemma~\ref{lem:level} it is an
extension of the frame through $H$. Since $k_d\ge\beta's$ and $H^2\le(n+2)^{2ac_1}$, the right-hand
side is at most $2^{-cs}$ with $c\coloneqq\eta_d\beta'/2$, provided that $s\ge n_0\log(n+2)$ for a
sufficiently large constant $n_0\ge n_1$.
\end{proof}

%% file: sec-merge.tex
\section{The merging step}\label{sec:merge}

This section proves Lemma~\ref{lem:step}. We keep the setting of Section~\ref{sec:invariant}, fix
$1\le j\le d$, and assume $\mathrm{Inv}_{j-1}(k;\sigma,\eta,\kappa)$ with distributions
$\cD_{j-1}$ and predictors $\pi_z\coloneqq\pi_{j-1,z}$ for $z\in Z_{j-1}$. The goal is
$\mathrm{Inv}_j(k';\sigma',\eta',\kappa')$ for a larger number $k'=Ck$ of marked names.

\subsection{Overlapping blocks}

A new code $q$ in band $j$ has to receive a bit that is legal for the marked set $B$ and equal to
a predictable value. By the inductive hypothesis we know how to fill the table below $q$ for a
marked set of $k$ names, and for such a table some bit is offered at $q$. Since the offered bit
may depend on the marked set, we would like to have many chances: $B$ is to contain many
$k$-element subsets, each with its own table. For each $q$ and small set $U$ of prescribed names
we will fix a bit that many tables offer with high probability over the remaining names and simulations.
Lemma~\ref{lem:cert} lets us transfer an offer
to the table for $B$, provided that the table for $B$ differs from the table of the subset only at
addresses of small total weight.

We enlarge the marked set from $k$ to $Ck$ names for a constant $C$, so at most $C$ of its
$k$-element subsets can be pairwise disjoint. For any small set of names, at least $3k$ of our
chosen subsets must avoid it. So the subsets, which we
call \emph{blocks}, must overlap, and their tables must be merged into one table. Two difficulties arise.
First, two blocks can disagree at an active code in bands $1,\dots,j-1$.
We evaluate its predictor on their common names and prefer the block that deviates from the
prediction. Fix one block, its names and its table. It can lose a comparison only if its opponent
deviates. Lemma~\ref{lem:opp} makes such deviations rare when the planted names in the opponent
are all common to both blocks. Extra planted names can also change the prediction, and we account
for these separately in~\eqref{eq:split}. This orientation matters because
the differences between a block and the merged table are charged with weights that depend on
its own table (Lemma~\ref{lem:charge}); under the opposite rule a block would be overruled by
deviations of its own table, which may be correlated with these weights, while the invariant
bounds one address at a time. Second, the blocks are
dependent, and the planted set $P$ of the invariant may lie in the common part of many blocks; here
the formulation of the invariant with planted sets is used, together with a design of the blocks in
which any two blocks have a small intersection and in which many blocks avoid any given small set
of names.

The proof follows this plan. The names of $B$ are placed on the positions $1,\dots,k'$ by a
uniformly random bijection, and the blocks are fixed sets of positions. Every small set of
positions, called an anchor, has its own family of blocks, all of which contain it and at least $3k$ of which avoid any given small set of positions outside it (property~\ref{B3}). In the
analysis the anchor is the set of positions that carry the planted set $P$, or a part $U$ of it,
so that the tables drawn for all its blocks, which we call simulations, see these names marked.
The simulation of a block is compared with the merged table by Lemma~\ref{lem:charge}, which charges
every difference that matters to faults, which occur only at single addresses at which the simulation
disagrees with the merged table (on $Z_0$) or at which the block is overruled (at codes of bands $1,\dots,j-1$; see Section~\ref{sec:merged}).
The bound~\eqref{eq:split} on these faults shows that for an address of $Z_{j-1}$ the old predictor remains correct
(Lemma~\ref{lem:old}). A code $q$ of band~$j$ needs a new predictor. This predictor queries the few names that
would cause faults of noticeable total mass if they belonged to $P$, collects those that do belong to $P$ into a set $U$, and returns
a bit $b(q,U)$ that many blocks of the anchor carrying $U$ are likely to offer
(Section~\ref{sec:heavy}); Lemma~\ref{lem:new} shows that the merged table stores this bit with
high probability.

\subsection{Constants and the block system}

Given $\sigma,\eta\in(0,1]$ and $\kappa\ge0$, put
\begin{equation}\label{eq:consts}
  \gamma\coloneqq\frac{\eta}{16},\qquad C\coloneqq\bigl\lceil e^{4(1+5\gamma)/\sigma}\bigr\rceil,
  \qquad k'\coloneqq Ck,
\end{equation}
and let $\tau$ be the largest real with
\begin{equation}\label{eq:tau}
  0<\tau\le\min\Bigl\{\frac{\sigma}{16},\frac{\gamma}{8}\Bigr\}\qquad\text{and}\qquad
  \tau\ln\frac{eC}{\tau}\le\frac{\gamma}{4}.
\end{equation}
We assume throughout that $k'\le s$, that $W_*\le e^{\gamma k}$, that $N\ge2k'^2$, and that $k$ is
larger than a constant that depends only on $\sigma$, $\eta$ and $\kappa$; the stronger lower bound
on $N$ that is needed in the end is specified in Section~\ref{sec:step-proof}. The elements of $[k']$ are called \emph{positions}, and a
set of at most $\tau k$ positions is an \emph{anchor}.

\begin{lemma}[Block system]\label{lem:blocks}
If $k$ is sufficiently large, there is a map that assigns to every anchor $I$ a set $\FamOp(I)$ of
$k$-element subsets of $[k']$, called the \emph{blocks} of $I$, with the following properties.
\begin{enumerate}[label=\textup{(B\arabic*)},leftmargin=3em]
\item\label{B1} Every block of $I$ contains $I$; every family has $\ceil{e^{\gamma k}}$ blocks;
  and there are at most $e^{2\gamma k}$ blocks in total.
\item\label{B2} If $\alpha$ is a block of $I$ and $\alpha'$ is a block of $I'$, and
  $(I,\alpha)\ne(I',\alpha')$, then $\alpha$ and $\alpha'$ have at most $\sigma k/2$ common
  positions. In particular the families of different anchors are disjoint.
\item\label{B3} For every anchor $I$ and every set $\Delta$ of at most $3\tau k$ positions outside
  $I$, at least $3k$ blocks of $I$ are disjoint from $\Delta$.
\item\label{B4} For two anchors $I,I'$ of the same size there is a permutation of $[k']$ that maps
  $I$ onto $I'$ and $\FamOp(I)$ onto $\FamOp(I')$.
\end{enumerate}
\end{lemma}

\begin{proof}
We choose the families at random. For every size $i\le\tau k$ choose a \emph{template}: a sequence
of $\ceil{e^{\gamma k}}$ independent uniformly random $(k-i)$-element subsets of $[k'-i]$. For
every anchor $I$ of size $i$ choose, independently of everything else, a uniformly random bijection
$\chi_I\colon[k'-i]\to[k']\setminus I$, and let $\FamOp(I)$ consist of the sets $I\cup\chi_I(t)$ for
the members $t$ of the template of size $i$. Then~\ref{B4} holds by construction, with the
permutation $\chi_{I'}\circ\chi_I^{-1}$ extended by a bijection from $I$ to $I'$. We show that the
remaining properties hold with positive probability, counting blocks with their indices for the
moment.

The number of anchors is at most $(\tau k+1)(eC/\tau)^{\tau k}\le e^{\gamma k/2}$ for large $k$,
by~\eqref{eq:tau}, so the number of indexed blocks is at most $e^{2\gamma k}$.

Consider two distinct indexed blocks $\alpha=I\cup\chi_I(t)$ and $\alpha'=I'\cup\chi_{I'}(t')$. If
they have more than $\sigma k/2$ common positions, then more than $\sigma k/4$ of these lie in
$\chi_I(t)$, because $\abs{I}\le\sigma k/16$. Given $\alpha'$, the set $\chi_I(t)$ is a uniformly
random $(k-i)$-element subset of the $k'-i$ positions outside $I$: if $I\ne I'$ this is so because
$\chi_I$ is independent of the templates and of $\chi_{I'}$, and if $I=I'$ because $t$ and $t'$ are
independent members of the template. A fixed set of $g$ positions is contained in $\chi_I(t)$ with
probability at most $((k-i)/(k'-i))^g\le C^{-g}$, and $\alpha'$ has at most $2^k$ subsets. So the
two blocks have more than $\sigma k/2$ common positions with probability at most
$2^kC^{-\sigma k/4}\le e^{-5\gamma k}$, by the choice of $C$. There are at most $e^{4\gamma k}$
pairs, so~\ref{B2} fails with probability at most $e^{-\gamma k}$; and when it holds, distinct
indexed blocks are distinct sets, which also gives~\ref{B1}.

For~\ref{B3} fix a size $i$ and a set $\Delta'$ of at most $3\tau k$ elements of $[k'-i]$. A member
of the template is disjoint from $\Delta'$ with probability at least
$(1-3\tau k/(k'-k))^{k}\ge e^{-6\tau k/(C-1)}\ge e^{-\gamma k/4}$. Here we use that
$(1-x)^k\ge e^{-2xk}$ for $0\le x\le1/2$, and that $\tau\le\gamma/8\le1/128$ and $C\ge55$, so that
$3\tau/(C-1)\le1/2$ and $6\tau/(C-1)\le\gamma/4$. The members are independent, so by the Chernoff bound fewer than $3k$ of
them are disjoint from $\Delta'$ with probability at most $\exp(-e^{3\gamma k/4}/8)$ for large
$k$. There are at most $(\tau k+1)2^{k'}$ choices of $i$ and $\Delta'$, and for an anchor $I$ and a
set $\Delta$ as in~\ref{B3} we may take $\Delta'=\chi_I^{-1}(\Delta)$. Hence~\ref{B3} fails with
probability tending to zero.
\end{proof}

We fix such a block system and an order of the blocks of each anchor.

\subsection{The merged distribution}\label{sec:merged}

Let $B$ be a set of $k'$ names. The distribution $\cD_j(B)$ is the distribution of the table $X$
produced as follows; the predictors $\pi_{j,q}$ for the codes $q$ of band $j$ that occur in the
last step are defined in Section~\ref{sec:heavy}, without reference to $\cD_j$.

\begin{enumerate}[leftmargin=2.2em]
\item \emph{Placement.} Choose a uniformly random bijection $\varphi\colon[k']\to B$. For a set
  $\alpha$ of positions, $\varphi(\alpha)$ is the set of names placed on $\alpha$.
\item \emph{Simulations.} For every block $\alpha$, draw a table $R^\alpha$ from
  $\cD_{j-1}(\varphi(\alpha))$, independently for different blocks given $\varphi$.
\item \emph{Preferences.} Let $z$ be an active code in bands $1,\dots,j-1$. A block $\alpha$
  \emph{beats} a block $\beta$ at $z$ if
  \[
     R^\alpha(z)\ne R^\beta(z)\qquad\text{and}\qquad\pi_z\bigl(\varphi(\alpha\cap\beta)\bigr)=R^\beta(z),
  \]
  that is, if the two simulations disagree at $z$ and the prediction from the common names sides
  with $\beta$. A block is a \emph{champion} at $z$ if it beats every block whose simulation
  disagrees with its own at $z$. All champions at $z$ agree there: two champions that disagreed would each
  have to beat the other. Let $\operatorname{pref}(z)$ be the common value $R^\alpha(z)$ of the champions
  $\alpha$ at $z$ if there is a champion, and $0$ otherwise.
\item \emph{Assembly.} Let $X$ agree with the base table for $B$ on $Z_0$. Among the strings of
  length at most $h_j$ outside $Z_0$, give every row and every label row its default content, and
  let $X$ be $0$ at all other strings that are not active codes. Then treat the active codes of
  bands $1,\dots,j$ of length at most $h_j$ in order of increasing length. For a code $z$ in bands
  $1,\dots,j-1$ put $X(z)\coloneqq\operatorname{pref}(z)$ if $\operatorname{pref}(z)\in\cC_j(z;X)$,
  and let $X(z)$ be the least element of $\cC_j(z;X)$ otherwise. For a code $q$ in band $j$ do the
  same with $\pi_{j,q}(B)$ in place of $\operatorname{pref}(z)$.
\end{enumerate}

When a code $z=\code(e,x)$ is treated, $X$ is defined at all shorter strings, and this part of $X$
is an extension of the frame through $\abs{z}-1\ge t_e(\abs{x})$, because $\abs{B}=k'\le s$ and
$\cC_j\subseteq\Legal$. The set $\cC_j(z;X)$ depends only on this part and contains $\cC_0(z;X)$,
which is nonempty by Lemma~\ref{lem:offers-exist}. Hence $X$ is a level-$j$ table for $B$. Planted sets occur only in the analysis. One draw of $X$ assigns all
addresses simultaneously, but the invariant only bounds the error at each single address, so the
estimates below concern one address at a time.

\subsection{Charging a change of the table to faults}

A simulation $R^\alpha$ is a table for the marked set $\varphi(\alpha)$, and we must compare it with
the table $X$ for the larger set $B$. The comparison uses only the following data, and we state it
in this generality because it will be used once more in Section~\ref{sec:labels}. Let $R$ be a
level-$(j-1)$ table and $X$ a level-$j$ table, possibly for different marked sets, and let
$\operatorname{pref}$ assign a bit to every active code of bands $1,\dots,j-1$ in such a way that
\begin{equation}\label{eq:prefrule}
  X(z)=\operatorname{pref}(z)\qquad\text{whenever }\operatorname{pref}(z)\in\cC_j(z;X).
\end{equation}
For every level-$(j-1)$ table $R$, every code $z$ in bands $1,\dots,j$ and every bit
$b\in\cC_{j-1}(z;R)$ we fix, once and for all, one system of weights $w_{z,b,R}$ as provided by
Lemma~\ref{lem:cert}; the weights are supported on $Z_{j-1}$ by~\eqref{eq:reach} and have total at
most $W$. For a code $z$ in bands $1,\dots,j-1$ we have $R(z)\in\cC_{j-1}(z;R)$, and we abbreviate
$w_{z,R}\coloneqq w_{z,R(z),R}$.

\begin{definition}\label{def:mass}
For a code $z$ in bands $1,\dots,j$, a bit $b\in\cC_{j-1}(z;R)$ and an address $z'\in Z_{j-1}$,
the \emph{mass} that $(z,b)$ places on $z'$ is
\[
  \mu_{z,b,R}(z')\coloneqq\sum\;w_{z,b,R}(z_1)\,w_{z_1,R}(z_2)\dotsm w_{z_{r-1},R}(z_r),
\]
where the sum is over all $r\ge1$ and all sequences $z_1,\dots,z_r=z'$ in which
$z_1,\dots,z_{r-1}$ are active codes of bands $1,\dots,j-1$.
\end{definition}

By~\eqref{eq:reach} the bands of $z,z_1,\dots,z_{r-1}$ decrease strictly, so $r\le d$ and
\begin{equation}\label{eq:mass}
  \sum_{z'}\mu_{z,b,R}(z')\le W+W^2+\dots+W^d\le W_* .
\end{equation}

\begin{definition}\label{def:fault}
The \emph{fault} of $R$, with respect to $X$ and $\operatorname{pref}$, at an address
$z'\in Z_{j-1}$ is the number $F(z')\in\bits$ defined as follows. For $z'\in Z_0$ it is
$\ind{X(z')\ne R(z')}$. For an active code $z'$ in bands $1,\dots,j-1$ it is
$\ind{\operatorname{pref}(z')\ne R(z')}$. For all other addresses it is~$0$.
\end{definition}

\begin{lemma}[Charging]\label{lem:charge}
With $R$, $X$ and $\operatorname{pref}$ as above, the following holds.
\begin{enumerate}[label=\textup{(\roman*)},leftmargin=2.2em]
\item For every active code $z$ in bands $1,\dots,j-1$,
  \[
    \ind{X(z)\ne R(z)}\le F(z)+\sum_{z'}\mu_{z,R(z),R}(z')\,F(z').
  \]
\item For every code $q$ in band $j$ and every $b\in\cC_{j-1}(q;R)$,
  \[
    \ind{b\notin\cC_j(q;X)}\le\sum_{z'}\mu_{q,b,R}(z')\,F(z').
  \]
\end{enumerate}
\end{lemma}

\begin{proof}
For $z'\in Z_{j-1}$ let $\delta(z')\coloneqq\ind{X(z')\ne R(z')}$. On $Z_0$ we have $\delta=F$ by
definition. At an address outside $Z_0$ that is not an active code, both tables have the same
default content, so $\delta(z')=0$. Now let $z'$ be an active code in bands $1,\dots,j-1$ with
$X(z')\ne R(z')$. Either $\operatorname{pref}(z')\ne R(z')$, or
$\operatorname{pref}(z')=R(z')\ne X(z')$, which by~\eqref{eq:prefrule} means that
$R(z')\notin\cC_j(z';X)$; in the second case Lemma~\ref{lem:cert}, applied to the bit
$R(z')\in\cC_{j-1}(z';R)$ and the table $X$, gives $1\le\sum_{z''}w_{z',R}(z'')\delta(z'')$. Thus
\[
  \delta(z')\le F(z')+\sum_{z''}w_{z',R}(z'')\,\delta(z'').
\]
Applying this inequality repeatedly, along decreasing bands, gives~(i). For~(ii),
Lemma~\ref{lem:cert} gives $\ind{b\notin\cC_j(q;X)}\le\sum_{z'}w_{q,b,R}(z')\delta(z')$, and the
same expansion applies.
\end{proof}

The lemma is deterministic. It replaces the requirement that every address used by $R$ survives in
$X$ by the weaker requirement that the faults have small total mass. The masses depend only on $R$.
The proof uses three properties of the tables: that $R(z)\in\cC_{j-1}(z;R)$ at the active codes
$z$ of bands $1,\dots,j-1$, that $R$ and $X$ agree at every address of $Z_{j-1}$ outside $Z_0$ that
is not an active code, and~\eqref{eq:prefrule}.

We apply the lemma to a block $\alpha$ with $R\coloneqq R^\alpha$, the merged table $X$ and the
preferences of Section~\ref{sec:merged}, for which~\eqref{eq:prefrule} is part of the assembly; the
resulting faults are denoted by $F^\alpha$. The tables $R^\alpha$ and $X$ extend the base tables
for $\varphi(\alpha)$ and for $B$, which by Lemma~\ref{lem:level} differ only in the row. Hence
\begin{equation}\label{eq:rowfault}
  F^\alpha(\rho_{n,s}(y))=\ind{y\in B\setminus\varphi(\alpha)}\qquad\text{for every name }y,
\end{equation}
and $F^\alpha$ vanishes at all other addresses of $Z_0$. The masses depend only on $\alpha$ and its
simulation, which will allow us to take expectations over everything else.

\subsection{Opponents and old addresses}

From now on we fix a set $P$ of at most $\tau k$ names and analyse the construction for the random
set $B$ of~\eqref{eq:inv}, that is, for $P$ together with $k'-\abs{P}$ uniformly random names
outside $P$. Then $\varphi$ is a uniformly random injection of $[k']$ into the set of names whose
image contains $P$. Condition on the position of each name in $P$ and on the restriction of $\varphi$
to a set $\alpha$ of positions. On the positions outside $\alpha\cup\varphi^{-1}(P)$ the map
$\varphi$ is then a uniform injection into the names outside $P\cup\varphi(\alpha)$.

For a block $\alpha$ let $\mathcal{G}_\alpha$ denote the following data: the positions of the
elements of $P$, the restriction of $\varphi$ to $\alpha$, and the simulation $R^\alpha$. For a
block $\beta\ne\alpha$, which we call an \emph{opponent} of $\alpha$, put
\begin{equation}\label{eq:planted}
  P_\beta\coloneqq\varphi(\alpha\cap\beta)\cup\bigl(P\cap\varphi(\beta)\bigr).
\end{equation}
This is the part of $\varphi(\beta)$ that is determined by $\mathcal{G}_\alpha$. By~\ref{B2}
and~\eqref{eq:tau} it has at most $(\sigma/2+\tau)k\le\sigma k$ elements.

\begin{lemma}[Opponents]\label{lem:opp}
Let $\alpha\ne\beta$ be blocks. Conditionally on $\mathcal{G}_\alpha$, the following holds.
\begin{enumerate}[label=\textup{(\roman*)},leftmargin=2.2em]
\item For every address $z\in Z_{j-1}$, we have
  $\Pr[R^\beta(z)\ne\pi_z(P_\beta)]\le e^{-\eta k}+2k^2/(N-k)$.
\item Every name $y$ outside $P\cup\varphi(\alpha)$ belongs to $B$ with probability at most
  $k'/(N-2k)$.
\end{enumerate}
\end{lemma}

\begin{proof}
Given $\mathcal{G}_\alpha$, the set $\varphi(\beta)\setminus P_\beta$ is a uniformly random set of
$k-\abs{P_\beta}$ names outside $P\cup\varphi(\alpha)$, and $R^\beta$ is drawn from
$\cD_{j-1}(\varphi(\beta))$. In~\eqref{eq:inv} for the planted set $P_\beta$, the set of
additional names is uniformly random outside $P_\beta$. This set avoids the at most $2k$ names of
$(P\cup\varphi(\alpha))\setminus P_\beta$ with probability at least $1-2k^2/(N-k)$, and conditioned
on this event it has the former distribution. Conditioning on an event of probability $1-\eps$
increases the probability of any other event by at most $\eps$, so~\eqref{eq:inv}
gives~(i). For~(ii), the at most $k'$
positions outside $\alpha$ that carry no element of $P$ receive distinct uniformly random names
from a set of at least $N-2k$ names.
\end{proof}

For old and new codes alike, separate out the faults that planted names outside $\varphi(\alpha)$
can cause. Define $T^\alpha(z')$ for $z'\in Z_{j-1}$ using only the placement on $\alpha$:
\begin{itemize}[leftmargin=1.5em]
\item At a row address $\rho_{n,s}(y)$ take $\{y\}$ if $y\notin\varphi(\alpha)$.
\item At an active code in bands $1,\dots,j-1$ take the union, over all opponents $\beta$,
of the traces of $\pi_{z'}$ on $\varphi(\alpha\cap\beta)$.
\item In all other cases take the empty set.
\end{itemize}
Put $D_0\coloneqq e^{2\gamma k}(e^{-\eta k}+2k^2/(N-k))+k'/(N-2k)$. Then
\begin{equation}\label{eq:split}
  \E[F^\alpha(z')\mid\mathcal{G}_\alpha]
    \le D_0+\abs{T^\alpha(z')\cap(P\setminus\varphi(\alpha))}.
\end{equation}
For row addresses use~\eqref{eq:rowfault} and Lemma~\ref{lem:opp}(ii).
At an active code in bands $1,\dots,j-1$ a fault means that $\alpha$ is not a champion, so some opponent $\beta$
has $R^\beta(z')\ne\pi_{z'}(\varphi(\alpha\cap\beta))$.
The probability that any opponent differs from its prediction $\pi_{z'}(P_\beta)$ is at most
$D_0$ by Lemma~\ref{lem:opp}(i) and~\ref{B1}. Otherwise the prediction changes when the common
names are extended to $P_\beta$. The original trace must then contain a name in
$P_\beta\setminus\varphi(\alpha\cap\beta)\subseteq P\setminus\varphi(\alpha)$.
All remaining faults vanish.

For $z\in Z_{j-1}$ we keep the old predictor: $\pi_{j,z}\coloneqq\pi_z$.

\begin{lemma}[Old addresses]\label{lem:old}
For every set $P$ of at most $\tau k$ names and every $z\in Z_{j-1}$,
\[
  \Pr\bigl[X(z)\ne\pi_z(P)\bigr]\le e^{-\eta k}
  +(1+W_*)\Bigl(e^{2\gamma k}\bigl(e^{-\eta k}+\tfrac{2k^2}{N-k}\bigr)+\tfrac{k'}{N-2k}\Bigr).
\]
\end{lemma}

\begin{proof}
Let $I$ be the set of positions of the elements of $P$; it is an anchor. Let $\alpha$ be the first
block of $I$ and $R\coloneqq R^\alpha$. The anchor $I$ is random, but it is part of the data
$\mathcal{G}_\alpha$, so we may fix $I$, and with it $\alpha$, and apply Lemma~\ref{lem:opp}. Given $I$, the set $\varphi(\alpha)$ consists of $P$ and of
$k-\abs{P}$ uniformly random names outside $P$, so~\eqref{eq:inv} for $\cD_{j-1}$ gives
$\Pr[R(z)\ne\pi_z(P)]\le e^{-\eta k}$. It remains to bound the probability that $X(z)\ne R(z)$.

Here $P\subseteq\varphi(\alpha)$, so~\eqref{eq:split} bounds every conditional fault probability
by $D_0$. The masses are fixed by $\mathcal{G}_\alpha$. At an active code in bands $1,\dots,j-1$,
Lemma~\ref{lem:charge}(i) and~\eqref{eq:mass} therefore bound the probability of
$X(z)\ne R(z)$ by $(1+W_*)D_0$. On $Z_0$ the discrepancy is itself a fault, and at all other
old addresses the tables agree.
\end{proof}

\subsection{The predictor of a new code}\label{sec:heavy}

Let $q$ be a code in band $j$. Its predictor has two parts: a bit $b(q,U)$ for every small set
$U$ of names, and a procedure that finds the part $U$ of the planted set on which the bit is to
depend. We begin with the bit. A block $\alpha$ \emph{offers} a bit $b$ at $q$ if
$b\in\cC_{j-1}(q;R^\alpha)$. Every block offers at least one bit.
Indeed, $R^\alpha$ extends the frame through $h_{j-1}$ by Lemma~\ref{lem:level}. Writing $q=\code(e,x)$,
we have $t_e(\abs{x})<\sqrt{\abs{q}}<\ell_0^{2^j}$ by Definition~\ref{def:code} and $t_e(\abs{x})\le H$, so $t_e(\abs{x})\le h_{j-1}$.
Thus $\cC_{j-1}(q;R^\alpha)\supseteq\cC_0(q;R^\alpha)\ne\emptyset$ by Lemma~\ref{lem:offers-exist}.

\begin{lemma}[Bit fixed in advance]\label{lem:prefbit}
For every code $q$ in band $j$ and every set $U$ of at most $\tau k$ names there is a bit $b(q,U)$
with the following property. Let $I$ be an anchor with $\abs{I}=\abs{U}$, and let $\psi$ be a
uniformly random injection of $[k']$ into the names with $\psi(I)=U$. Given $\psi$, draw the tables
$R^\alpha$ of the blocks of $I$ independently from $\cD_{j-1}(\psi(\alpha))$.
With probability at least $1-2e^{-\tau^2k/(2C)}$, for every set $\Delta$ of at most $\tau k$
positions outside $I$, at least $k$ blocks of $I$ disjoint from $\Delta$ offer $b(q,U)$ at $q$.
\end{lemma}

\begin{proof}
By~\ref{B4} the probability for either bit is the same for all anchors of this size.
Fix $I$. Each position outside $I$ receives an independent uniform name outside $U$.
For each block $\alpha$ of $I$, assign its private random seed to any position of $\alpha\setminus I$.
The seed can be a finite list with an independent draw from $\cD_{j-1}(G)$ for each possible
$k$-set $G$. For distinct names use the entry for the set on $\alpha$. All names and seeds are mutually independent.
Each position outside $I$ gives one coordinate consisting of its name and all seeds assigned there.
Conditioning on distinct names gives the required law, since each block contains $I$ and the order of $U$ on $I$ is immaterial.

Let $G_b$ consist of the outcomes with distinct names for which some allowed $\Delta_b$ leaves
fewer than $k$ blocks disjoint from $\Delta_b$ offering $b$.
If two outcomes, one in each $G_b$, differ only at a set $\Delta'$ of at most $\tau k$ coordinates,
then by~\ref{B3} at least $3k$ blocks avoid $\Delta_0\cup\Delta_1\cup\Delta'$.
Each has the same names and seed in both outcomes, hence the same nonempty set of offers.
At least $k$ of them offer a common bit $b$, contradicting the choice of $\Delta_b$.

By Lemma~\ref{lem:farsets} some $G_b$ has probability at most $e^{-(\tau k)^2/(2k')}$.
Take this bit as $b(q,U)$. Distinctness has probability at least $1/2$ since $N\ge2k'^2$,
so conditioning on it at most doubles the bound.

The conclusion also holds for the placement alone, possibly with a different bit, if we count
a block when its conditional probability of offering that bit is at least $1/2$.
Simply omit the seeds, since each block then counts for at least one bit.
\end{proof}

We turn to the procedure that finds $U$. Let $q$ be a code in band $j$, let $P$ be the planted
set, and let $U\subseteq P$. If a block
$\alpha$ of the anchor carrying $U$ contains no further element of $P$ and offers the bit
$b=b(q,U)$, Lemma~\ref{lem:charge}(ii) transfers the offer to $X$ unless faults of total mass at
least $1$ occur. The elements of $P\setminus U$ are prescribed, and they can cause faults
in two ways: such a name can be one that the simulation of $\alpha$ sees unmarked in the
row, and it can be queried by a predictor in a comparison of $\alpha$ with another block that
contains it. The predictor of $q$ must therefore find out which elements of $P$ matter. It cannot
query all names, but only few names can matter with noticeable mass, and it suffices to query
those. To identify them we simulate the blocks of the anchor carrying $U$, with no other names prescribed.

\begin{definition}\label{def:rec}
For $\abs U\le\tau k$ use the bit $b=b(q,U)$ of Lemma~\ref{lem:prefbit} with simulations.
The \emph{recording experiment} draws a uniform anchor $I$ of size $\abs U$, then a uniform
injection $\psi$ of $[k']$ into the names with $\psi(I)=U$. Given $\psi$, draw
$R^\alpha\sim\cD_{j-1}(\psi(\alpha))$ independently for the blocks $\alpha$ of $I$.
Use $\psi$ for $\varphi$ in $T^\alpha$.
The \emph{recorded mass} of $y$ and the query set are
\[
\rec(y)\coloneqq\sum_{\alpha\text{ offering } b}\ \sum_{z':\,y\in T^\alpha(z')}
        \mu_{q,b,R^\alpha}(z'),\qquad
\Heavy(q,U)\coloneqq\{y\notin U:\E[\rec(y)]\ge e^{-k}/2\},
\]
where the outer sum runs over blocks of $I$ offering $b$ at~$q$.
\end{definition}

Each trace contains at most $e^{\kappa k}$ names. By~\ref{B1} there are at most
$e^{2\gamma k}$ opponents and at most $2e^{\gamma k}$ blocks of $I$, so~\eqref{eq:mass} gives
\begin{equation}\label{eq:recmax}
 \sum_y\rec(y)\le2e^{\gamma k} W_*\bigl(1+e^{2\gamma k}e^{\kappa k}\bigr)
 \le e^{(\kappa+1)k}.
\end{equation}
Averaging and dividing by $e^{-k}/2$ gives
\begin{equation}\label{eq:heavy}
 \abs{\Heavy(q,U)}\le2e^{(\kappa+2)k}.
\end{equation}

\begin{definition}\label{def:newpred}
The predictor $\pi_{j,q}$ works as follows on a set $P$ of names. Start with $U\coloneqq\emptyset$.
As long as $\abs{U}<\floor{\tau k}$, query all names in $\Heavy(q,U)$; if one of them belongs to
$P$, add the first such name to $U$ and repeat, and otherwise stop. Return $b(q,U)$ for the final
set $U$, which we denote by $U(P)$.
\end{definition}

By~\eqref{eq:heavy} the depth of $\pi_{j,q}$ is at most $e^{(\kappa+3)k}$. We have
$U(P)\subseteq P$, and if $\abs{P}\le\tau k$, then
\begin{equation}\label{eq:notheavy}
  \text{no element of $P\setminus U(P)$ belongs to $\Heavy(q,U(P))$:}
\end{equation}
either the procedure stopped because no queried name was in $P$, or $U(P)$ has $\floor{\tau k}$
elements and then $U(P)=P$.

\subsection{New codes}

\begin{lemma}[New codes]\label{lem:new}
For every code $q$ in band $j$ and every set $P$ of at most $\tau k$ names,
\begin{multline*}
  \Pr\bigl[X(q)\ne\pi_{j,q}(P)\bigr]\le
2e^{-\tau^2k/(2C)}+\tau k\,e^{-k}+2e^{4\gamma k}e^{-\eta k}\\
  +\frac{e^{(\kappa+5)k}}{N}.
\end{multline*}
\end{lemma}

\begin{proof}
Let $U\coloneqq U(P)$ and $b\coloneqq b(q,U)$. Let $I$ and $J$ be
the sets of positions of the elements of $U$ and of $P\setminus U$. Call a block
\emph{admissible} if it is a block of $I$ and disjoint from $J$; an admissible block $\alpha$
satisfies $\varphi(\alpha)\cap P=U$. Consider the following events.
\begin{itemize}[leftmargin=2.6em]
\item[$E_1$:] the trace of $\pi_{j,q}$ on $P$ contains an element of $B\setminus P$.
\item[$E_2$:] no admissible block offers $b$.
\item[$E_3$:] the sum of $\sum_{z'}\mu_{q,b,R^\alpha}(z')F^\alpha(z')$ over all admissible blocks
  $\alpha$ that offer $b$ is at least~$1$.
\end{itemize}
If none occurs, the trace gives $\pi_{j,q}(B)=\pi_{j,q}(P)=b$. Some admissible block offers $b$,
and its charge is less than $1$, so Lemma~\ref{lem:charge}(ii) gives $b\in\cC_j(q;X)$.
The assembly rule then gives $X(q)=b=\pi_{j,q}(P)$.
Write $\nu\coloneqq k'^2/(N-k')$; this is
an upper bound for the total variation distance between a uniformly random injection of at most
$k'$ positions into the names outside $P$ and one into the names outside $U$.

\emph{The event $E_1$.} The trace of $\pi_{j,q}$ on $P$ is a fixed set of at most
$e^{(\kappa+3)k}$ names, and a fixed name outside $P$ belongs to $B$ with probability at most
$k'/(N-k')$.

\emph{The event $E_2$.} Given $I,J$, the positions outside $I\cup J$ carry a uniform injection
into the names outside $P$. Replacing it by one into the names outside $U$ changes the
probability of $E_2$ by at most $\nu$. Indeed, the admissible blocks use only these positions
and $I$, and given the same names we can use the same simulations.
Off $J$ the replacement has the law of $\psi$ in Lemma~\ref{lem:prefbit}. Taking $\Delta=J$ there gives
$\Pr[E_2\mid I,J]\le\nu+2e^{-\tau^2 k/(2C)}$.

\emph{The event $E_3$.} Fix $I,J$. For each admissible block $\alpha$, the offer and its masses
are determined by $\mathcal G_\alpha$, and $P\setminus\varphi(\alpha)=P\setminus U$.
By~\eqref{eq:split} and~\eqref{eq:mass}, the conditional expected contribution of $\alpha$ to
the sum in $E_3$ given $\mathcal G_\alpha$ is at most $W_*D_0$ plus the mass it records for
the names in $P\setminus U$ using the actual placement and simulation.
A block making no offer of $b$ contributes zero.

Compare this recorded mass with Definition~\ref{def:rec} at the same anchor $I$.
Condition the experiment on the names outside $I$ avoiding $P\setminus U$.
This event has probability at least $1-k'\abs{P\setminus U}/(N-\abs U)\ge1/2$ by a union bound, since $\abs{P\setminus U}\le k'-\abs U$ and $N\ge2k'^2$.
On the positions outside $J$, the conditioned placement has exactly the actual distribution
given $I,J$. The same holds for the simulations of the admissible blocks.
Since $T^\alpha$ uses only positions in $\alpha$, we may therefore bound the expected mass
from admissible blocks by counting \emph{all} blocks of $I$ in the conditioned experiment.
Conditioning increases the expectation of a nonnegative quantity by at most a factor two here.

Finally $I$ is uniform, just as in the experiment. Averaging over $I,J$ and applying Markov's
inequality and~\eqref{eq:notheavy} gives
\[
\Pr[E_3]\le 2e^{\gamma k}W_*D_0+2\sum_{y\in P\setminus U}\E[\rec(y)]
\le 2e^{\gamma k}W_*D_0+\tau k\,e^{-k}.
\]

Adding the three bounds, using $W_*\le e^{\gamma k}$ and collecting all terms that contain $N$ in
the denominator, we obtain the claim for sufficiently large~$k$.
\end{proof}

In the proof, the block $\alpha$ to which Lemma~\ref{lem:charge}(ii) is applied is chosen after
the simulations are known. The bound on $E_3$ covers every such choice, because it bounds the sum
in $E_3$ over all admissible blocks that offer $b$: each term of that sum is estimated with
one block and its simulation fixed, and the terms are added by linearity of expectation.

\subsection{Proof of Lemma~\ref{lem:step}}\label{sec:step-proof}

Let $\gamma$, $C$ and $\tau$ be as in~\eqref{eq:consts} and~\eqref{eq:tau}, and put
\[
  \sigma'\coloneqq\frac{\tau}{C},\qquad\kappa'\coloneqq\kappa+3,\qquad D\coloneqq\kappa+6,\qquad
  \xi\coloneqq\min\Bigl\{\frac{\eta}{2},\frac{\tau^2}{2C}\Bigr\},\qquad\eta'\coloneqq\frac{\xi}{2C}.
\]
Assume $k\ge k_*$, $k'=Ck\le s$, $N\ge e^{Dk}$ and $W_*\le e^{\gamma k}$, where $k_*$ is a
sufficiently large constant; in particular $N\ge2k'^2$, as was assumed above. The distributions $\cD_j(B)$ of Section~\ref{sec:merged} are
distributions on level-$j$ tables. The predictors are $\pi_{j,z}=\pi_z$ for $z\in Z_{j-1}$, the
predictors of Definition~\ref{def:newpred} for the codes of band $j$, and constants for the
remaining addresses of $Z_j$, which carry default content. Their depths are at most
$e^{(\kappa+3)k}\le e^{\kappa'k'}$.

A planted set for $\mathrm{Inv}_j(k';\sigma',\eta',\kappa')$ has at most $\sigma'k'=\tau k$
elements, so Lemmas~\ref{lem:old} and~\ref{lem:new} apply. Since $\gamma=\eta/16$ and
$W_*\le e^{\gamma k}$, every term in these two lemmas that does not contain $N$ is at most
$(k+4)e^{-\xi k}$, and each lemma has at most four such terms. Every term that contains $N$ is at
most
$e^{(\kappa+5)k}/N\le e^{-k}$. Hence, for $k\ge k_*$, both error probabilities are at most
$e^{-\xi k/2}=e^{-\eta'k'}$, which is~\eqref{eq:inv} for $\mathrm{Inv}_j(k';\sigma',\eta',\kappa')$.
\qed

\medskip

With Lemma~\ref{lem:step}, the proofs of Proposition~\ref{prop:inv} and of
Lemma~\ref{lem:fel-sol} in Section~\ref{sec:invariant} are complete, and so is the proof of
part~\ref{it:sol} of Theorem~\ref{thm:oracle-formal}.

%% file: sec-labels.tex
\section{Unboundedly many labels}\label{sec:labels}

This section proves Lemma~\ref{lem:fel-lab}. We fix $f$, $M$ and $\delta$ as in that lemma, the
exponent $a=a(M)$ of~\eqref{eq:horizon-lab}, a length $n$, and a frame $(R_0,E)$ through a length
$u<n$ that is safe through the horizon. We write
\[
  m\coloneqq m_f(n),\qquad\ell_0\coloneqq2n+2m+4,\qquad H\coloneqq\ell_0^{\,a},\qquad
  d\coloneqq\floor{\log a},
\]
and define $W$ and $W_*$ by~\eqref{eq:W} and~\eqref{eq:Wstar} with these values of $H$ and $d$. The
\emph{label row} is the label row $(n,m)$, whose addresses have length $\ell_0$. The bands, the
lengths $h_j$ and the sets $Z_j$ are defined as in Section~\ref{sec:invariant} with the present
value of $\ell_0$. Then~\eqref{eq:reach} holds with the label row in place of the row, and
Lemma~\ref{lem:offers-exist} holds with the same proof.

\subsection{Differences from the case of solutions}

For $R^A_s$ the table agreed with a fixed reference with high probability at each address
separately. For labels we must hide
the set of occupied colours, and the table necessarily reveals some information about it. Consider a service whose
verifier $V^b$ accepts the marked addresses of the label row whose colour $c$ satisfies
$c\equiv b\pmod 2$. If all occupied colours have the same parity, the legal bit at the corresponding code is
forced and reveals it. What can be hidden is which of the $2^n$ addresses $\rho'_{n,m}(c,y)$ of a
colour $c$ are marked, and we can arrange that the table depends only on a small part of the information about
the occupied colours.

To this end we regard colours as subsets of a small ground set and occupy only colours that
contain a prescribed set $T$, the \emph{constraint}. In the end $T$ will consist of one
uniformly random element $i$. On average over $i$, a run on the reference table rarely
outputs a colour containing~$i$. The reference table is fixed before $i$ is chosen, so the reference bit at a code
must be legal, with high probability, for every constraint. Such a bit exists because constraints
can be combined: if one constraint excluded the bit $0$ and another excluded the bit $1$, a table
for the union of the two constraints would offer no bit at all. The union is a larger constraint,
which is why the constraints at lower levels must be allowed to be larger, by a factor of two for
each level. Finally, a label row may contain any number of marked addresses. Tables can therefore be merged by
taking the union of their marked addresses, which replaces the block system of
Section~\ref{sec:merge}.

\subsection{Colours as sets, and tables for a constraint}

Put
\[
  v\coloneqq\floor{\log m},\qquad w\coloneqq\floor{\sqrt{v}},
\]
and assume $w\ge2^d$. Since $\binom{v}{w}\le2^v\le m$, we can fix a map $c\mapsto U_c$ from the set
$[m]$ of colours onto the set of all $w$-element subsets of $[v]$. A \emph{constraint} is a set
$T\subseteq[v]$, and a colour $c$ \emph{satisfies} $T$ if $T\subseteq U_c$. Every constraint with at
most $w$ elements is satisfied by some colour.

A \emph{content} is a nonempty set of addresses of the label row. The \emph{base table} for a
content, and the \emph{level-$j$ tables} for a content, are defined as in
Definition~\ref{def:level}, except that among the strings longer than $u$ the label row has the
given content, and every row and every other label row has its default content. Lemma~\ref{lem:level} holds with the same proof: the base table is well defined,
outside the label row it does not depend on the content, and every level-$j$ table is an extension
of the frame through $h_j$. The definitions and results of Section~\ref{sec:merge} on masses and
faults, in particular~\eqref{eq:mass} and Lemma~\ref{lem:charge}, apply to these tables without
change. A level-$j$ table \emph{satisfies} a constraint $T$ if every colour that is occupied in its
label row satisfies~$T$.

\begin{definition}\label{def:refsystem}
Let $0\le j\le d$. A \emph{reference system of level $j$} consists of a table
$R^{\mathrm{ref}}_j$ through $h_j$, which is $0$ on the label row and need not be an extension of
the frame, and, for every
constraint $T$ with at most $2^{d-j}$ elements, a probability distribution $\cD_j(T)$ on level-$j$
tables that satisfy $T$. Its \emph{error} is the largest value of
\[
  \Pr\bigl[X(z)\ne R^{\mathrm{ref}}_j(z)\bigr]
\]
over all such constraints $T$ and all $z\in Z_j$, where $X$ is drawn from $\cD_j(T)$.
\end{definition}

\begin{lemma}\label{lem:lab-base}
There is a reference system of level $0$ with error at most $2^{-n}$.
\end{lemma}

\begin{proof}
Let $R^{\mathrm{ref}}_0$ be $0$ on the label row and agree with the base tables elsewhere. For a
constraint $T$ with at most $2^d\le w$ elements, fix a colour $c_T$ that satisfies $T$, and let
$\cD_0(T)$ be the distribution of the base table for the content $\{\rho'_{n,m}(c_T,y)\}$, where
$y\in\bits^n$ is uniformly random. Such a table differs from the reference only at one address of
the label row, and every address of the label row is marked with probability at most $2^{-n}$.
\end{proof}

\begin{lemma}[Label step]\label{lem:lab-step}
Let $1\le j\le d$ and put $\Lambda\coloneqq n2^v$. If there is a reference system of level $j-1$ with
error $e_{j-1}$, then there is a reference system of level $j$ with error at most
\[
  2^{-n}+(1+W_*)\Lambda^2e_{j-1}.
\]
\end{lemma}

\begin{proof}
Let $R^{\mathrm{ref}}_{j-1}$ and $\cD_{j-1}$ form the given system. As in
Section~\ref{sec:merge}, a table $R$ \emph{offers} a bit $b$ at a code $q$ of band $j$ if
$b\in\cC_{j-1}(q;R)$, and every level-$(j-1)$ table offers at least one bit at~$q$.

\emph{The reference bits.} We claim that for every code $q$ of band $j$ there is a bit $b(q)$ with
the following property: for every constraint $T$ with at most $2^{d-j}$ elements there is a
constraint $S(q,T)\supseteq T$ with at most $2^{d-j+1}$ elements such that a table drawn from
$\cD_{j-1}(S(q,T))$ offers $b(q)$ at $q$ with probability at least $1/2$. Otherwise there are
constraints $T_0$ and $T_1$ with at most $2^{d-j}$ elements such that, for each $b\in\bits$ and
every constraint $S\supseteq T_b$ with at most $2^{d-j+1}$ elements, a table drawn from
$\cD_{j-1}(S)$ offers $b$ with probability less than $1/2$. Then a table drawn from
$\cD_{j-1}(T_0\cup T_1)$ offers each of the two bits with probability less than $1/2$, although
it always offers at least one of them, which is impossible.

\emph{The reference.} Let $R^{\mathrm{ref}}_j$ agree with $R^{\mathrm{ref}}_{j-1}$ on $Z_{j-1}$,
let $R^{\mathrm{ref}}_j(q)\coloneqq b(q)$ for the codes $q$ of band $j$, and let it have the
default content, common to all level-$j$ tables, at the remaining strings.

\emph{The distributions.} Let $T$ be a constraint with at most $2^{d-j}$ elements. The table for
$T$ is assembled from $n$ independent tables for every constraint $S\supseteq T$ with at most $2^{d-j+1}$ elements, among them the constraints $S(q,T)$. Each
of the $n$ tables for $S(q,T)$ offers $b(q)$ at $q$ with probability at least $1/2$, so with
probability at least $1-2^{-n}$ one of them does; this is used for the new codes below. For every
constraint $S\supseteq T$ with at most $2^{d-j+1}$ elements and every $i\in[n]$ draw a table
$R^{S,i}$ from $\cD_{j-1}(S)$, all independently. These are at most $\Lambda$ tables, the
\emph{samples}.

\emph{Assembly.} We first set a provisional bit $P(z)$ at every address.
On $Z_{j-1}$ let $P$ differ from $R^{\mathrm{ref}}_{j-1}$ exactly where at least one sample
does. Thus the provisional content of the label row is the union of the sample contents,
since the reference is zero there. Elsewhere on $Z_{j-1}$, whenever the samples agree,
$P$ takes their common value. On $Z_j\setminus Z_{j-1}$ put $P=R^{\mathrm{ref}}_j$.

Keep these bits except at active codes of bands $1,\dots,j$. There, in order of
increasing length, take $P(z)$ if it belongs to $\cC_j(z;X)$ and the least element
of $\cC_j(z;X)$ otherwise. As in Section~\ref{sec:merged}, these sets are nonempty.
The resulting level-$j$ table $X$ satisfies $T$ since each occupied colour comes from a sample.
Let $\cD_j(T)$ be its distribution.

\emph{Faults.} For a fixed sample $R$ use $P$ as the preference in Definition~\ref{def:fault}.
On $Z_{j-1}$ its fault $F_R(z')$ is exactly $\ind{P(z')\ne R(z')}$, since outside $Z_0$
and the old active codes the samples agree. A fault requires another sample to differ
from the reference. Independence and a union bound give
\begin{equation}\label{eq:lab-fault}
  \E[F_R(z')\mid R]\le\Lambda e_{j-1}.
\end{equation}

\emph{Error at one address.} Fix $z\in Z_j$ and write $b=R^{\mathrm{ref}}_j(z)$.
By a union bound $\Pr[P(z)\ne b]\le\Lambda e_{j-1}$.
When $P(z)=b$, an error requires an active code in bands $1,\ldots,j$ at which
$b$ is rejected, that is, $b\notin\cC_j(z;X)$.
At an old code $P(z)=b$ means that every sample has bit $b$, so use the first sample.
At a new code one of the $n$ samples for $S(z,T)$ offers $b$ except with probability at most $2^{-n}$.

In either case rejection in the presence of such a sample $R$ implies
\[
   \sum_{z'}\mu_{z,b,R}(z') F_R(z')\ge1
\]
by Lemma~\ref{lem:charge}(i) at old codes, where $F_R(z)=0$, and part~(ii) at new codes.
For each of the at most $n$ designated samples, count the sum as zero if $R(z)\ne b$
at an old code or if $R$ does not offer $b$ at a new one.
Its expectation is at most $W_*\Lambda e_{j-1}$ by conditioning only on $R$ and
using~\eqref{eq:mass} and~\eqref{eq:lab-fault}.
Thus by Markov's inequality and a union bound the error is at most
\[
  \Lambda e_{j-1}+2^{-n}+nW_*\Lambda e_{j-1}
  \le 2^{-n}+(1+W_*)\Lambda^2 e_{j-1}.
\]
\end{proof}

\subsection{Proof of Lemma~\ref{lem:fel-lab}}

We have $m\le n+2$, hence $\ell_0\le4n+8$, and $H$, $W_*$ and $\Lambda\le nm$ are bounded by polynomials
in $n$ whose degrees depend only on $a$. Let $n_0$ be so large that $n\ge n_0$ and $m\ge n_0$
imply $w\ge2^d$ and $w/v\le\delta/2$. By Lemmas~\ref{lem:lab-base}
and~\ref{lem:lab-step} there is a reference system of level $d$ with error
\[
  e_d\le(d+1)\bigl((1+W_*)\Lambda^2\bigr)^{d}\,2^{-n},
\]
and, increasing $n_0$ if necessary, we may assume that $2H\sqrt{e_d}\le\delta/2$.

Choose $i$ uniformly in $[v]$ and then draw $X$ from $\cD_d(\{i\})$.
Let $B$ be the set of occupied colours in its label row. Each colour $c$ lies in $B$
only if $i\in U_c$, so $\Pr[c\in B]\le w/v$.
The reference $R^{\mathrm{ref}}_d$ is fixed. The circuit makes fewer than $H$ queries,
all in $Z_d$, where each address differs from the reference with probability at most $e_d$
even conditional on $i$. By Corollary~\ref{cor:avghybrid}, the expected probability of
outputting an occupied colour is at most $w/v+2H\sqrt{e_d}\le\delta$.
Some table $X$ achieves at most the expectation, and it is an extension of the frame through
$H=h_d$. \qed

\medskip

This proves Lemma~\ref{lem:fel-lab}. Together with Lemma~\ref{lem:fel-sol} it completes the proof
of Theorem~\ref{thm:oracle-formal}, and hence of Theorem~\ref{thm:oracle}.

Unlike a solution of $R^A_s$, a colour cannot be tested in polynomial time relative to $A$: such a test
would let an algorithm try all $m_f(n)$ colours, contrary to
Theorem~\ref{thm:oracle-formal}\ref{it:lab}. The transducer $N^A_f$ certifies a colour by any of
its marked addresses, and only the number of colours is bounded, by~$f(n)$; Remark~\ref{rem:bounds}
explains why $f$ must be unbounded. The marked addresses themselves admit no logarithmic bound: for the oracle $A$
and every $f$ as in Theorem~\ref{thm:oracle-formal}\ref{it:lab}, the number of marked addresses in the
label row $(n,m_f(n))$ is not $O(\log n)$. Suppose it were. Consider the search problem relative to
$A$ whose solutions, for an input of length $n\ge1$, are the pairs $(c,y)$, in a fixed injective
encoding, such that the address $\rho'_{n,m_f(n)}(c,y)$ is marked in $A$, and whose only solution for
the empty input is the empty string. A proposed solution is tested with one query, the problem is
total because $A$ is well formed, and every input of length $n$ would have $O(\log n)$ solutions.
Since $\Qp$ holds relative to $A$, Remark~\ref{rem:logrel} would give a function, computable in
polynomial time with oracle $A$, that finds such a pair $(c,y)$ on input $1^n$. The colour $c$ is
occupied, so an algorithm that outputs it contradicts
Theorem~\ref{thm:oracle-formal}\ref{it:lab} with $\delta=1/2$. This excludes a bound $O(\log n)$ on
the whole row as a function of $n$; it says nothing about a single length or a single colour.

%% file: sec-window.tex
\section{Windows for the number of solutions}\label{sec:window}

Theorem~\ref{thm:log} assumes only an upper bound on the number of solutions.
Suppose that on every input of length $n$ the number lies in a
\emph{window} $[L(n),K(n)]$. A lower bound lets us select a bit that
depends on several distinct solutions at once.

\begin{theorem}\label{thm:window}
Assume $\Qp$. Let $R$ be a search problem, and let $L,K\colon\N\to\N$ be computable in polynomial
time, with $1\le L\le K$ and $K$ polynomially bounded, such that every input of length $n$ has at
least $L(n)$ and at most $K(n)$ solutions. If
\[
   \bigl(K(n)-L(n)\bigr)^2=O\bigl(K(n)\log n\bigr),
\]
then $R$ is solved by a function computable in polynomial time.
\end{theorem}

For $L=1$ this recovers Theorem~\ref{thm:log}. After proving the bound, we show
that the exponent is sharp up to constant factors in a single-layer query
model with sufficiently many candidates. For general windows the corresponding
question with nested queries remains open.

\subsection{A vote among \texorpdfstring{$L$}{L} solutions}

Suppose that an input is known to have at least $L$ solutions. A transducer may then guess $L$
distinct solutions and write a bit that depends on all of them. If there are exactly $L$ solutions,
the guessed set is unique. Each bit of its lexicographically first solution is then the only
value of a total binary transducer, so under $\Qp$ we can recover that solution bit by bit. If the number $k$ of solutions is only
known to lie between $L$ and $K$, the transducer can still let the guessed solutions vote. Give
every solution $y$ a sign $\chi_y\in\pmone$ and let $Z$ be the sum of the signs of all solutions.
The sum over any $L$ solutions differs from $Z$ by at most $k-L\le K-L$, so whenever $Z$ exceeds
$2(K-L)$, every guess reports a sum that exceeds $K-L$. Since $Z\le k$, this can happen only if
$2(K-L)<k$. In the proof below the votes are used only at lengths with $K-L<K/16$, where
$k\ge L>15K/16$. At all other lengths $K^2/256\le(K-L)^2=O(K\log n)$ by the hypothesis of
Theorem~\ref{thm:window}, so every input has $O(\log n)$ solutions, and Theorem~\ref{thm:log}
applies. When $K-L<K/16$ and the signs are random, $Z$ is of order
$\sqrt{k}$, and it exceeds $2(K-L)$ with probability $e^{-O(1+(K-L)^2/K)}$; this is where the
quantity $(K-L)^2/K$ comes from.

To turn such votes into an algorithm we need many signs for every
solution, forming a code that can be decoded from a small correlation, and an explicit small
sample space on which the sum $Z$ is still large often enough. The decoding is that of
Section~\ref{sec:log}. For the sample space we distribute the solutions into a small number $t$ of
buckets and multiply the signs of each bucket by a common sign, in all $2^t$ ways; one of these
ways aligns the signs of all bucket sums.

\subsection{Proof of Theorem~\ref{thm:window}}

Let $R$, $L$ and $K$ be as in the theorem, let $p$ be a polynomial bounding the length of the
solutions, and assume $\Qp$. On an input $x$ of length $n$ write $L\coloneqq L(n)$,
$K\coloneqq K(n)$, $g\coloneqq K-L$ and $S\coloneqq\Sol_R(x)$, so that $k\coloneqq\abs{S}$ satisfies
$L\le k\le K$. Let
\[
  t\ \text{be the least power of two with}\ t\ge128\,(1+g^2/K).
\]
By the hypothesis $g^2=O(K\log n)$ of the theorem, $t=O(\log n)$, so $2^t$ is bounded by a
polynomial in~$n$.

\paragraph{Few solutions.} If $K\le2t$, use Algorithm~\ref{alg:log} for the problem that
agrees with $R$ on these lengths and has the empty string as its only solution on all
other inputs. This problem has $O(\log n)$ solutions per input.

\paragraph{Many solutions.} From now on $K>2t$. Then $g^2\le Kt/128<K^2/256$, hence
\begin{equation}\label{eq:kbig}
  g<K/16\qquad\text{and}\qquad k\ge L>K/2>t .
\end{equation}

\emph{The outer code.} Let $D$ be the least power of two greater than $p(n)$, and let $\iota$ map a
string $y$ of length at most $p(n)$ to the string $y10\cdots0$ of length $D$, as in
Section~\ref{sec:log}. Put
\[
  \eps\coloneqq\frac{1}{2^{t+1}K},
\]
and let $\F$ be the smallest field of Lemma~\ref{lem:fields} with more than $64D/\eps^4$ elements;
its size $q$ is at most $(64D/\eps^4)^2$, which is polynomial in $n$. For a solution $y$ let
$p_y\coloneqq\sum_{i<D}\iota(y)_iX^i\in\F[X]$. Two distinct solutions have distinct polynomials of
degree less than $D$, which agree at fewer than $D$ elements of $\F$. As
$\binom k2D\le K^2D/2\le q/2$,
\begin{equation}\label{eq:distinct}
  \text{for at least half of the elements $a\in\F$ the symbols $p_y(a)$, $y\in S$, are distinct.}
\end{equation}

\emph{The inner code.} A \emph{seed} is a tuple
$\omega=(h_0,h_1,c_0,c_1,c_2,c_3,\zeta)\in\F^6\times\pmone^t$; the set of seeds is $\Omega$. For
$b\in\F$ let $h_\omega(b)\in[t]$ be one more than the number encoded by the first $\log t$ bits of
$h_1b+h_0$,
let $\xi_\omega(b)\in\pmone$ be the sign whose exponent is the first bit of
$c_0+c_1b+c_2b^2+c_3b^3$, and put
\[
  \chi_b(\omega)\coloneqq\xi_\omega(b)\,\zeta_{h_\omega(b)} .
\]
Thus $h_\omega$ distributes the symbols into $t$ buckets, and $\zeta$ assigns a sign to each bucket.
We use four-wise independent signs as in the second-moment estimator of Alon, Matias and
Szegedy~\cite{AlonMatiasSzegedy1999}, and pairwise independent bucket hashes as in the
CountSketch of Charikar, Chen and Farach-Colton~\cite{CharikarChenFarachColton2004}. Here we
enumerate all choices of the bucket signs to form a code.

\begin{lemma}\label{lem:seeds}
Let $\omega$ be a uniformly random seed.
\begin{enumerate}[label=\textup{(\roman*)},leftmargin=2.2em]
\item For distinct $b,b'\in\F$ the buckets $h_\omega(b)$ and $h_\omega(b')$ are independent and
  uniformly distributed in~$[t]$.
\item For at most four distinct elements $b$ of $\F$ the signs $\xi_\omega(b)$ are independent and
  uniformly distributed.
\item The hash $h_\omega$, the signs $\xi_\omega$ and the bucket signs $\zeta$ are independent. In
  particular $\E[\chi_b\chi_{b'}]=0$ for $b\ne b'$.
\end{enumerate}
\end{lemma}

\begin{proof}
For $b\ne b'$ the map $(h_0,h_1)\mapsto(h_1b+h_0,h_1b'+h_0)$ is a bijection of $\F^2$, and the first
$\log t$ bits of a uniformly random element of $\F$ are uniformly random. For four distinct points
the map from $(c_0,\dots,c_3)$ to the four values of the cubic is a bijection of $\F^4$, by the
Vandermonde determinant, and the first bit is a nonzero $\F_2$-linear functional on $\F$. The three
parts of the seed are chosen independently, and
$\E[\chi_b\chi_{b'}]=\E[\xi_\omega(b)\xi_\omega(b')]\,\E[\zeta_{h_\omega(b)}\zeta_{h_\omega(b')}]$.
\end{proof}

\emph{The votes.} On input $(x,a,\omega)$ with $a\in\F$ and $\omega\in\Omega$, a transducer
guesses a set $Y$ of $L$ distinct solutions of $x$ and writes the bit
$\ind{\sum_{y\in Y}\chi_{p_y(a)}(\omega)>g}$. On all other inputs it writes~$0$.
It is total since $k\ge L$. By $\Qp$ it has a polynomial-time selector. For fixed $x$
write $F(a,\omega)$ for the selector's answer on $(x,a,\omega)$.
Algorithm~\ref{alg:window} uses these bits as votes.

\begin{algorithm}[H]
\caption{Finding a solution by voting when $K>2t$}\label{alg:window}
\Input{an instance $x$ with $L\le\abs{\Sol_R(x)}\le K$ and access to the vote selector $F$}
\Output{a string $y$ with $(x,y)\in R$}
\ForEach{$a\in\F$}{
  evaluate $F(a,\omega)$ for every seed $\omega\in\Omega$\;
  $\mathcal L_a\gets\{b\in\F:\E_\omega[F(a,\omega)\chi_b(\omega)]\ge\eps/2\}$\;
}
apply Algorithm~\ref{alg:list} to $(\mathcal L_a)_{a\in\F}$ with $D$ as above, $\Lambda=4/\eps^2$ and $\alpha=\eps/2$\;
\ForEach{listed polynomial with coefficient vector $\iota(y)$ after padding to length $D$}{
  \If{$(x,y)\in R$}{
    \Return $y$\;
  }
}
\end{algorithm}

To see why the votes suffice, let
\[
  Z(a,\omega)\coloneqq\sum_{y\in S}\chi_{p_y(a)}(\omega).
\]
The sum over a set $Y$ of $L$ solutions differs from $Z$ by at most $k-L\le g$. Since $F$ is the
vote of some set $Y$, we have $Z>0$ whenever $F=1$, and $F=1$ whenever $Z>2g$. Consequently
\begin{equation}\label{eq:vote}
  F\,Z\ \ge\ \max\{0,\ Z-2g\}\qquad\text{at every point }(a,\omega).
\end{equation}

\begin{lemma}\label{lem:votecorr}
If the symbols $p_y(a)$, $y\in S$, are distinct, then $\E_\omega[F(a,\omega)Z(a,\omega)]\ge2^{-t}$.
\end{lemma}

\begin{proof}
For $j\in[t]$ let $Z_j$ be the sum of the signs $\xi_\omega(p_y(a))$ over the solutions $y$ whose
symbol lies in bucket $j$. Then $Z=\sum_j\zeta_jZ_j$, and the $Z_j$ do not depend on $\zeta$. By
Lemma~\ref{lem:seeds}, expanding the powers and keeping the terms in which every sign occurs an
even number of times,
\[
  \E\,Z_j^2=\frac kt,\qquad\E\,Z_j^4=\frac kt+\frac{3k(k-1)}{t^2}\le4\Bigl(\frac kt\Bigr)^2,
\]
where the last inequality uses $k\ge t$ from~\eqref{eq:kbig}. H\"older's inequality in the form
$\E\,Z_j^2\le(\E\abs{Z_j})^{2/3}(\E\,Z_j^4)^{1/3}$ gives $\E\abs{Z_j}\ge\tfrac12\sqrt{k/t}$. Fix the
hash and the signs $\xi_\omega$. For bucket signs with $\zeta_jZ_j=\abs{Z_j}$ for every $j$ we
have $Z=\sum_j\abs{Z_j}$, and for all other bucket signs $FZ\ge0$; so by~\eqref{eq:vote} the mean of
$FZ$ over $\zeta$ is at least $2^{-t}(\sum_j\abs{Z_j}-2g)$. Averaging over the hash and the signs,
\[
  \E_\omega[FZ]\ \ge\ 2^{-t}\Bigl(\tfrac12\sqrt{kt}-2g\Bigr)\ \ge\ 2^{-t},
\]
because $kt\ge\tfrac K2\cdot128\,(1+g^2/K)=64(K+g^2)$ and therefore
$\tfrac12\sqrt{kt}\ge4\sqrt{K+g^2}\ge2g+1$.
\end{proof}

\emph{Decoding.} By~\eqref{eq:distinct}, Lemma~\ref{lem:votecorr} and~\eqref{eq:vote}, the mean of
$FZ$ over all $a$ and $\omega$ is at least $2^{-t-1}$. Since $Z$ is a sum of $k\le K$ terms, some
solution $y^*\in S$ satisfies
\[
  \E_{a,\omega}\bigl[F(a,\omega)\,\chi_{p_{y^*}(a)}(\omega)\bigr]\ \ge\ \frac{2^{-t-1}}{K}=\eps .
\]
The functions $\chi_b$ are orthonormal by Lemma~\ref{lem:seeds} and $\E_\omega[F^2]\le1$, so by
Bessel's inequality $\abs{\mathcal{L}_a}\le4/\eps^2$. As in the proof of Theorem~\ref{thm:log},
$p_{y^*}(a)\in\mathcal{L}_a$ for at least $\eps q/2$ elements $a$, and Lemma~\ref{lem:listrec},
with $\Lambda=4/\eps^2$ and $\alpha=\eps/2$, produces a list of fewer than $q$ polynomials that
contains $p_{y^*}$. Its coefficients give $\iota(y^*)$, and $y^*$ passes the final test.
The number of seeds is $q^62^t$, so all steps take
time polynomial in $n$. \qed

\begin{remark}\label{rem:smallgap}
When $K-L=O(\log n)$, votes are not needed, and Theorem~\ref{thm:window} follows from the proof
of Theorem~\ref{thm:log}. Let the transducer of that proof guess $L(n)$ distinct solutions instead
of one, and let it write the bit that belongs to the lexicographically first of the guessed
solutions. On an input with $k$ solutions, this is one of the $k-L(n)+1\le g+1$ lexicographically
first solutions. The selected bits, written as signs, therefore agree at every point with the function
$\chi_y$ of one of at most $g+1$ solutions, and the proof of Theorem~\ref{thm:log} applies with
$g+1$ in place of~$K$. Its final test outputs a solution of the input, which need not be one of
these $g+1$ solutions. For larger $g$ only one step of this argument fails: the correlation
$2^{-g}$ that Lemma~\ref{lem:odd} guarantees is too small to be used in polynomial time, and
this is where the votes of the present section are needed.
\end{remark}

\subsection{The single-layer query model}

To study how many votes suffice, we count queries to the membership and answer tables.

\begin{definition}\label{def:model}
Let $1\le L\le K\le N$ be integers. A \emph{predicate} is a function from the $L$-element subsets
of $[N]$ to $\bits$. Let $\Phi$ be a set of predicates and let $S\subseteq[N]$ be a set of
\emph{marked} names with $L\le\abs{S}\le K$. An \emph{answer table} $F\colon\Phi\to\bits$ is
\emph{legal} for $S$ if for every $\varphi\in\Phi$ there is an $L$-element set $Y\subseteq S$ with
$F(\varphi)=\varphi(Y)$. An algorithm may query the membership table $y\mapsto\ind{y\in S}$ and the
answer table. For a quantum algorithm a query is an oracle gate, as in
Section~\ref{sec:prelim}, for the table on the disjoint union of $[N]$ and $\Phi$ that agrees
with the membership table on $[N]$ and with $F$ on $\Phi$. Both kinds of queries are counted, all
other operations are free, and $S$ and $F$ are fixed before the algorithm starts. It
\emph{solves the search problem} if, for every such $S$ and every answer table that is legal for
$S$, it outputs a marked name with probability at least~$2/3$.
\end{definition}

A predicate models the bit that a transducer writes after guessing $L$
solutions. The selector can use a different $L$-element set for each answer.
There is a single layer of questions, since a predicate cannot inspect the
answers to other predicates.

\begin{theorem}\label{thm:query}
Let $1\le L\le K\le N$ be integers and $g\coloneqq K-L$.
\begin{enumerate}[label=\textup{(\alph*)},leftmargin=2.2em]
\item\label{it:q-upper} For a suitable set of predicates there is a quantum algorithm that solves
the search problem with $O(e^{g^2/(2K)})$ queries.
\item\label{it:q-lower} If $N\ge2^{3K}$, then for every set of predicates every quantum algorithm
  that solves the search problem makes at least $e^{g^2/(4K)}/7$ queries.
\end{enumerate}
\end{theorem}

For $N\ge2^{3K}$ the exponent is therefore determined up to constant factors
by $g^2/K$. In the oracle of Theorem~\ref{thm:oracle}, a verifier can itself
query the bits selected for other pairs of verifiers. The lower bound here
does not apply to such nesting.

The lower bound follows the pattern of Section~\ref{sec:invariant} in its simplest form. Every
predicate has a reference answer, a bit that is a legal answer for all but a small fraction of the
marked sets of size $K$; it is found with Lemma~\ref{lem:farsets}. The run of an algorithm on a
random marked set with such answers is therefore close to its run on the reference, in which no
name is marked and every answer is the reference answer, and the output of the latter run does
not depend on the marked set.

\begin{proof}[Proof of Theorem~\ref{thm:query}\ref{it:q-lower}]
Fix a predicate $\varphi$. Call a $K$-tuple of distinct names \emph{bad for the bit $b$} if
$\varphi(Y)\ne b$ for every $L$-element subset $Y$ of its entries, and let $G_b$ be the set of
these tuples. A tuple in $G_0$ and a tuple in $G_1$ agree in fewer than $L$ coordinates, since the
names in $L$ common coordinates would form a set $Y$ with $\varphi(Y)\ne0$ and $\varphi(Y)\ne1$;
so their Hamming distance is greater than $g$. By Lemma~\ref{lem:farsets}, for some bit
$r(\varphi)$ a tuple of $K$ independent uniformly random names lies in $G_{r(\varphi)}$ with
probability at most $e^{-g^2/(2K)}$. The names are distinct with probability at least $1/2$, as
$N\ge K^2$. Hence, for a uniformly random set $S$ of $K$ names, the bit $r(\varphi)$ is the value
of $\varphi$ on some $L$-element subset of $S$ except with probability at most $2e^{-g^2/(2K)}$.

For a set $S$ of $K$ names let $F_S(\varphi)\coloneqq r(\varphi)$ if this bit is the value of
$\varphi$ on some $L$-element subset of $S$, and $F_S(\varphi)\coloneqq1-r(\varphi)$ otherwise.
This answer table is legal for $S$. Compare the run of a $T$-query algorithm on $S$ and $F_S$ with
its run on the \emph{reference}, in which no name is marked and the answers are $r(\varphi)$. For
uniformly random $S$, every single entry of the two tables differs from the reference with
probability at most $\delta\coloneqq\max\{K/N,\,2e^{-g^2/(2K)}\}$.
Each name lies in $S$ with probability $K/N$. Applying Corollary~\ref{cor:avghybrid}
on the address set $[N]\sqcup\Phi$ with target $S$ bounds the expected probability of
outputting a marked name by
\begin{equation}\label{eq:qlower}
  \frac{2K}{N}+8T^2\delta .
\end{equation}
If $N\ge2^{3K}$, then $2K/N\le1/4$ and $\delta=2e^{-g^2/(2K)}$, so a success probability of at
least $2/3$ for every $S$ requires $16T^2e^{-g^2/(2K)}\ge5/12$, and hence
$T\ge e^{g^2/(4K)}/7$.
\end{proof}

For the upper bound we use votes with respect to random signs given by the power vectors of
Section~\ref{sec:log}, and Fourier sampling~\cite{BernsteinVazirani1997}. The first lemma is a
standard lower bound for the tail of a sum of random signs; we include a proof because we need
explicit constants.

\begin{lemma}\label{lem:anti}
Let $Z$ be the sum of $k$ independent uniformly random signs $X_1,\dots,X_k$, and let $0\le m<k$
be an integer.
Then $\Pr[Z>m]\ge2^{-64}e^{-m^2/k}$.
\end{lemma}

\begin{proof}
Give the independent signs mean $\theta\coloneqq\min\{1,(m+2\sqrt k)/k\}$. Under this law
$\abs{Z-k\theta}<2\sqrt k$ with probability at least $3/4$ by Chebyshev's inequality.
Then $Z>m$, also when $\theta=1$ since then $Z=k$ almost surely.
Put $r\coloneqq m/\sqrt k$. As $1+x\le e^{x-x^2/4}$ for $-1\le x\le1$ by differentiation,
the likelihood ratio on this event satisfies
\[
  \prod_{i=1}^k(1+\theta X_i)
  \le e^{\theta Z-k\theta^2/4}
  \le \exp\bigl(3(r+2)^2/4+2(r+2)\bigr)
  \le e^{r^2+32}.
\]
Here $\theta\sqrt k\le r+2$ and the last two exponents differ by $(r-10)^2/4$.
Hence $\Pr[Z>m]\ge(3/4)e^{-r^2-32}\ge 2^{-64}e^{-r^2}$ under uniform signs.
\end{proof}

\begin{proof}[Proof of Theorem~\ref{thm:query}\ref{it:q-upper}]
Let $\mathbb{K}$ be a field of Lemma~\ref{lem:fields} with at least $N$ elements, whose elements
are the strings of length $\mu$, identify the names with distinct elements of $\mathbb{K}$, and
let $v(y)\in\F_2^{D}$, with $D\coloneqq2K\mu$, be the power vector of Section~\ref{sec:log}. Any
set of at most $2K$ of these vectors is linearly independent over $\F_2$, because a linear relation with
coefficients in $\F_2$ among the vectors $(1,y,\dots,y^{2K-1})$ over $\mathbb{K}$ is excluded by
the Vandermonde determinant. For $u\in\F_2^D$ and a name $y$ put
$X_y(u)\coloneqq(-1)^{\langle u,v(y)\rangle}$, and let $\Phi$ consist of the predicates
\[
  \varphi_u(Y)\coloneqq\ind{\textstyle\sum_{y\in Y}X_y(u)>0}\qquad(u\in\F_2^D).
\]

Fix $S$ with $k\coloneqq\abs{S}$ and a legal answer table, written as signs
$F(u)\in\pmone$, where $F(u)=1$ stands for the answer $1$. Let $Z(u)\coloneqq\sum_{y\in S}X_y(u)$
and $m\coloneqq k-L$. As in~\eqref{eq:vote}, $F(u)=1$ if $Z(u)>m$ and $F(u)=-1$ if
$Z(u)<-m$. For uniformly random $u$ the signs $X_y(u)$, $y\in S$, are independent and uniform,
because the vectors $v(y)$ are linearly independent.

Write $V\coloneqq\operatorname{span}\{v(y):y\in S\}$. We show that Fourier sampling returns a nonzero
element of $V$ with probability at least $p_0\coloneqq 2^{-63}e^{-g^2/K}$. Such an element will identify a
nonempty subset of $S$.

On the two strict tails the vote is forced. Set
$H\coloneqq\ind{Z>m}-\ind{Z<-m}$. Then
\[
p\coloneqq\Pr[\abs Z>m]=\E[FH]=\E[H^2]
\ge 2^{-63}e^{-m^2/k}\ge p_0
\]
by symmetry, Lemma~\ref{lem:anti} and monotonicity of $(k-L)^2/k$ for $k\ge L$.
Also $\E H=0$ by symmetry. As a function of the signs $X_y$ for $y\in S$, $H$ is a linear
combination of their products, each a character with frequency in $V$.
Thus, writing $\hat F(\sigma)\coloneqq\E_u[F(u)(-1)^{\langle u,\sigma\rangle}]$ and similarly for $H$,
Parseval's identity and Cauchy--Schwarz give
\[
p^2=\left(\sum_{\sigma\in V\setminus\{0\}}\hat F(\sigma)\hat H(\sigma)\right)^2
\le p\sum_{\sigma\in V\setminus\{0\}}\hat F(\sigma)^2 .
\]

One query on a uniform superposition of $u$, with answer qubit
$(\lvert0\rangle-\lvert1\rangle)/\sqrt2$, gives phase $-F(u)$.
We compute and uncompute the address of $\varphi_u$ while retaining $u$.
Hadamards therefore give each $\sigma$ squared amplitude $\hat F(\sigma)^2$.

Without measuring, reversibly decode $\Gamma(\sigma)$ by Lemma~\ref{lem:moments}.
If it is a nonempty set of valid names, query its first name and flag success if marked.
Otherwise query name $1$ and leave the flag off.
For $\sigma\in V\setminus\{0\}$ we have $\sigma=\sum_{y\in Y}v(y)$ for some nonempty $Y\subseteq S$,
so $\Gamma(\sigma)=Y$ and the test succeeds. The trial and its inverse each make two queries to the fixed tables.

Amplitude amplification for unknown success probability~\cite[Theorem~3]{BrassardHoyerMoscaTapp2002}
finds a marked name in at most $C/\sqrt{p_0}$ expected queries for an absolute constant $C$.
Stopping after $\ceil{3C/\sqrt{p_0}}$ queries gives failure probability at most $1/3$ by Markov's
inequality and costs $O(e^{g^2/(2K)})$ queries.
\end{proof}

The deterministic search of Theorem~\ref{thm:window} uses
$(K\log N)^{O(1)}\,2^{O(1+g^2/K)}$ queries with the answer table as selector.
Indeed, $t=O(1+g^2/K)$ and each name takes $O(\log N)$ bits.
For $K>2t$ the votes of Algorithm~\ref{alg:window} are predicates and
$q=(K\log N)^{O(1)}2^{O(t)}$. The algorithm makes $q^7\,2^t$ queries on pairs
$(a,\omega)$ and tests fewer than $q$ candidates for membership.
For $K\le2t$, apply each bit predicate of Algorithm~\ref{alg:log} to the lexicographically
first element of the $L$-element set, as in Remark~\ref{rem:smallgap}. The query count
is polynomial in $\log N$ and $2^K\le2^{2t}$.

\paragraph{Set-valued queries.} The lower bound extends from predicates on $L$-element sets to set-valued queries with certificates of small weight. A
\emph{set-valued query} is a rule $\psi$ that assigns to every set $S$ of marked names with
$L\le\abs{S}\le K$ a nonempty set $\Legal(\psi,S)\subseteq\bits$ of legal answers. Let $\Psi$ be a
family of set-valued queries. An answer table $F\colon\Psi\to\bits$ is \emph{legal} for $S$ if
$F(\psi)\in\Legal(\psi,S)$ for every $\psi\in\Psi$; the queries of an algorithm and their number
are as in Definition~\ref{def:model}, with $\Psi$ in place of $\Phi$. We say that $\psi$ has
\emph{certificates of weight $W$} if for every $L$-element set $Y$ of names there are a bit
$c_\psi(Y)\in\Legal(\psi,Y)$ and weights $w_\psi^Y(z)\ge0$, for names $z\notin Y$, of total at most
$W$, such that
\begin{equation}\label{eq:qcert}
  \ind{c_\psi(Y)\notin\Legal(\psi,S)}\le\sum_{z\in S\setminus Y}w_\psi^Y(z)\qquad
  \text{for every $K$-element set }S\supseteq Y .
\end{equation}

A predicate $\varphi$ is the set-valued query with
$\Legal(\varphi,S)\coloneqq\{\varphi(Y):Y\subseteq S,\ \abs{Y}=L\}$; it has certificates of weight $0$, with
$c_\varphi(Y)\coloneqq\varphi(Y)$. A nondeterministic procedure $\psi$ that inspects at most $W$ names, may use
that a name is unmarked, and has an accepting computation for every $S$ is a set-valued query
whose legal answers for $S$ are the bits written by its accepting computations. It has
certificates of weight $W$: fix one accepting computation for $Y$, let $c_\psi(Y)$ be the bit that
it writes, and give weight $1$ to the names that it found unmarked.

Finally, let $V^0,V^1$ be
quantum verifiers that make at most $t$ queries to the
membership table and satisfy $\max_b\lambda_{V^b}(S)\ge2/3$ for every $S$ with
$L\le\abs{S}\le K$, where $\lambda_{V^b}(S)$ is the largest acceptance probability of $V^b$ for
the marked set $S$. The pair is a set-valued query $\psi$ with
$\Legal(\psi,S)\coloneqq\{b:\lambda_{V^b}(S)\ge9/16\}$. Let $c_\psi(Y)$ be a
bit with $\lambda_{V^{c_\psi(Y)}}(Y)\ge2/3$. The argument that proves Lemma~\ref{lem:cert}, applied to
an optimal witness for $V^{c_\psi(Y)}$ on $Y$, with the decrease $2/3-9/16>1/16$ of the acceptance
probability in place of $1/(16d)$, gives certificates of weight $W=1024\,t^2$.

\begin{proposition}\label{prop:qgeneral}
Let $N\ge K^2$, and let $\Psi$ be a family of set-valued queries, each with certificates of weight
$W$. For every quantum algorithm with $T$ queries there are a set $S$ of $K$ names and an answer
table that is legal for $S$ for which the
algorithm outputs a marked name with probability at most $2K/N+8T^2\delta$, as
in~\eqref{eq:qlower}, where now
\[
  \delta\coloneqq\max\Bigl\{\frac KN,\ 2e^{-g^2/(2K)}+\binom KL\frac{Wg}{N-L}\Bigr\},
\]
and the last term is read as $0$ when $g=0$.
\end{proposition}

\begin{proof}
For $\psi\in\Psi$ let $r(\psi)$ be the reference bit that the proof of
Theorem~\ref{thm:query}\ref{it:q-lower} assigns to the predicate $Y\mapsto c_\psi(Y)$. Let $S$ be
a uniformly random set of $K$ names in a uniformly random order. For a fixed set
of $L$ positions, let $Y$ be the set of names in these positions. Given $Y$, the remaining names
form a uniformly random $g$-element set outside $Y$, so the right-hand side of~\eqref{eq:qcert}
has expectation at most $Wg/(N-L)$ and is at least $1$ with at most this probability. By the union
bound over the sets of positions, with probability at least $1-\binom KLWg/(N-L)$ we have
$c_\psi(Y)\in\Legal(\psi,S)$ for all $L$-element sets $Y\subseteq S$ simultaneously, and then
$r(\psi)$ is legal for $S$ whenever it is the value $c_\psi(Y)$ of some such $Y$. The answer table
that returns $r(\psi)$ when it is legal, and a legal bit otherwise, therefore differs from the
reference with probability at most $\delta$ at each entry, and the proof concludes as the proof
of Theorem~\ref{thm:query}\ref{it:q-lower} does.
\end{proof}

The union bound over all $\binom KL$ sets of positions is affordable here because the names can be
taken from a large set: when $N\ge2^{3K}$, the last term of $\delta$ is at most $2KW\,2^{-2K}$, since
$\binom KL\le2^K$, $g\le K$ and $N-L\ge2^{3K-1}$, and this is exponentially small in $K$ when, for
instance, $W$ is polynomial in $K$. It replaces, in a single layer, the block systems of
Section~\ref{sec:merge}. Proposition~\ref{prop:qgeneral} is not used elsewhere. It is the bridge
from the certificates of Section~\ref{sec:cert} to the single-layer model: the lower bound for a
single layer holds for all set-valued queries with certificates of small weight, and pairs of quantum verifiers have such certificates. What an oracle
construction must handle beyond this is the nesting of questions described in
Section~\ref{sec:oracle}.

\subsection{Windows relative to an oracle}\label{sec:window-open}

Relative to the oracle $A$ of Theorem~\ref{thm:oracle-formal}, the rows are search problems with
between $1$ and $s(n)$ solutions. Copies of the solutions give windows with a larger lower end. Let
$L,K\colon\N\to\N$ be computable in polynomial time, with $1\le L\le K$ and $K$ polynomially
bounded, and suppose that $K/L$ is not $O(\log n)$. Then the function $s\coloneqq\floor{K/L}$ is
computable in polynomial time and polynomially bounded, $s\ge1$, and $s(n)/\log n$ is unbounded.
Let $R\coloneqq R^A_s$ be the search problem of~\eqref{eq:Rs}, and let $R'$ be the search problem
in which the solutions of an input $x$ of length $n\ge0$ are the pairs $(i,y)$ of a number
$i\in[L(n)]$ and a solution $y$ of $x$ in $R$; for the empty input these are the $L(0)$ pairs
whose second component is the empty string. Every input of length $n$ has at least $L(n)$ and at most $L(n)s(n)\le K(n)$
solutions in $R'$, and a solution is tested with one query.

Let $M$ be a polynomial-time quantum
algorithm, and let $M'$ be the algorithm that runs $M$ and outputs $y$ if the output of $M$ is a
pair $(i,y)$, and the empty string otherwise. Whenever $n\ge1$ and $M^A(1^n)$ is a solution of
$1^n$ in $R'$, the output of $M'$ lies in
$\row_{n,s(n)}(A)$. By Theorem~\ref{thm:oracle-formal}\ref{it:sol}, applied to $s$ and $M'$, there
are a constant $c>0$ and infinitely many $n$, along which $s(n)/\log n$ tends to infinity, with
\[
  \Pr\bigl[\,M^A(1^n)\text{ is a solution of $1^n$ in }R'\,\bigr]\le2^{-c\floor{K(n)/L(n)}} .
\]
Hence, relative to $A$, for every such window there is a search problem with at least $L(n)$ and
at most $K(n)$ solutions for which the success probability of every polynomial-time quantum
algorithm is, at infinitely many lengths, exponentially small in $K(n)/L(n)$. For such a window
$(K-L)^2/K$ is not $O(\log n)$ either, since $(K-L)^2/K\ge K/4\ge K/(4L)$ whenever $K\ge2L$.

This leaves the windows in which $K/L=O(\log n)$ while $(K-L)^2/K$ is not $O(\log n)$. We call
them \emph{narrow}, and for them the relativized question is open. Copies do not help here: for a narrow window they start from rows with at most
$\floor{K/L}=O(\log n)$ marked names, and since $\Qp$ holds relative to $A$, such rows are searched in
polynomial time relative to $A$ by Remark~\ref{rem:logrel}. A
direct treatment would require that every row have at least $L$ marked names, and the next remark
explains why the method of Sections~\ref{sec:invariant} and~\ref{sec:merge} then breaks down when
$K<2L$. The narrow windows with $K\ge2L$, to which the remark does not apply, remain open as well.
When $K/L$ is bounded, the method does not apply to them either: every table of the induction
must have at least $L$ marked names, while each of the $d=\floor{\log a}$ merging steps of
Proposition~\ref{prop:inv} multiplies their number by a constant factor of at least~$2$
(Lemma~\ref{lem:step}), so that $K/L\ge2^d$ would be needed, and $a=a(M)$ is unbounded as
the algorithm $M$ varies. When $K/L$ is unbounded, we do not know whether the method can be adapted.

\begin{remark}\label{rem:obstacle}
Suppose the designated rows $(n,s(n))$ are required to have between $L(n)$ and $K(n)$ marked
names, with $K<2L$. Take $s(n)=K(n)^2$ so that the size bound below holds for large $k$.
Consider a merge to level $j$ with $L\le k\le K$ names per block. The invariant of Section~\ref{sec:invariant}
must already predict the active codes in $Z_{j-1}$ on a block of size $k$.

Let $Q$ consist of the names beginning with $k$ zeros. A uniform $k$-set meets $Q$ with
probability at most $k2^{-k}$. For $N\ge e^{(\kappa+6)k}$ as in Lemma~\ref{lem:step},
$\abs{Q}=N2^{-k}>e^{\kappa k}+k$.
On valid unary $(n,k)$ both verifiers compute $L(n)$ and guess that many distinct marked names.
The first requires all outside $Q$, the second at least one in $Q$. The first accepts other inputs.
With only this service active the frame is safe. Its polynomial code length allows an active code in
$Z_{j-1}$ for a sufficiently large horizon and a later merge.
On the empty planted set the predictor must return the first bit for large $k$, since only that
bit is legal when the marked set avoids $Q$ and the error bound is $e^{-\eta k}$.
Planting $k-L+1$ names of $Q$ outside the trace leaves the answer unchanged, yet now only
the second bit is legal. Thus the invariant cannot accommodate planted sets larger than $k-L$.

In the merging step two
blocks of $k$ names inside a marked set of at most $K$ names share at least $2k-K$ names, and
these act as a planted set for each other. The step therefore requires $2k-K\le k-L$, that is,
$K\ge k+L\ge2L$. This is an obstruction to the method of this paper. It does not exclude an
oracle for narrow windows by other means, and we make no claim about that case.
\end{remark}

%% file: sec-conclusion.tex
\section{Open problems and a computable label bound}\label{sec:conclusion}

\paragraph{Narrow windows.} The main question left open by this paper is whether
the condition $(K-L)^2/K=O(\log n)$ of
Theorem~\ref{thm:window} is optimal relative to an oracle. Is there an oracle relative to which
$\Qp$ holds and, for every pair of polynomial-time computable bounds $1\le L\le K$ with $K$
polynomially bounded and $(K-L)^2/K$ not in $O(\log n)$, some search problem with at least
$L(n)$ and at most $K(n)$ solutions on every input of length $n$ is solved by no function
computable in polynomial time? Theorem~\ref{thm:oracle} gives this for $L=1$
and, as shown in Section~\ref{sec:window-open}, for all windows in which $K/L$ is not
$O(\log n)$. In the single-layer model with $N\ge2^{3K}$ candidate names, Theorem~\ref{thm:query} gives the corresponding
query lower bound for every window, but it does not cover the oracle, in which a verifier can query
the bits selected for other verifiers.
The question is open for the \emph{narrow} windows, in which $K/L=O(\log n)$ while $(K-L)^2/K$ is not
$O(\log n)$, for instance for $L=\ceil{K/2}$ with $K(n)/\log n$ unbounded. For $K<2L$, Remark~\ref{rem:obstacle} sketches why our method breaks down, and
Section~\ref{sec:window-open} explains why it does not reach the narrow windows with $K\ge2L$ and
bounded $K/L$ either. For the remaining narrow windows, in which $K/L$ is unbounded, we do not know whether the method can be adapted.

\paragraph{Strength of the lower bounds.} In Theorem~\ref{thm:oracle}, every
polynomial-time quantum algorithm is defeated at infinitely many lengths: its success probability is
at most $2^{-c\,s(n)}$ in part~\ref{it:i-sol} and less than any given $\delta>0$ in
part~\ref{it:i-lab}. The constant $c>0$ depends on the algorithm. We do
not know whether there is an oracle as in Theorem~\ref{thm:oracle} relative to which every
polynomial-time quantum algorithm is defeated at all but finitely many lengths when
$s(n)/\log n\to\infty$ and $f(n)\to\infty$. Nor do we know whether there is one relative to
which every such algorithm finds a solution with probability at most $2^{-c\,s(n)}$ at infinitely
many lengths, for a constant $c$ that does not depend on the algorithm. The first question needs
the two growth conditions: at the lengths at which $s(n)\le k\log n$, or $f(n)\le k$, for a fixed
positive integer $k$, the relativized form of Theorem~\ref{thm:log} (Remark~\ref{rem:logrel}), or of the
constant-label theorem, yields a polynomial-time algorithm that succeeds, because these lengths
are recognized in polynomial time and $\Qp$ holds relative to the oracle.

\paragraph{The unrelativized question.} Whether $\Qp$ implies $\Qh$ without an oracle remains open.
By Theorem~\ref{thm:log}, any counterexample must fall outside the logarithmic bound on the
number of solutions. The following polynomial-time variant of the question of
Fenner et al.~\cite{FennerFortnowNaikRogers2003} also remains open. Is there an unbounded polynomial-time computable $f\ge1$ for which $\Qp$
yields polynomial-time selectors for all total transducers with at most $f(n)$ labels on inputs
of length $n$? Theorem~\ref{thm:oracle} rules out a relativizing proof for every such $f$ and
every larger bound.

\paragraph{A computable label bound.} Fenner et al.\ ask for a nonconstant function without specifying a time
bound. We show that a computable $f$ with $f(n)\to\infty$ suffices.
Enumerate the clocked nondeterministic polynomial-time transducers $T_1,T_2,\dots$.
Let $b_i$, if it exists, be the first length $n\ge i$ at which $T_i$ has more than $i$ labels on
some input. Put $f(n)\coloneqq\min\bigl(\{n+1\}\cup\{i:b_i=n\}\bigr)$.
To compute $f(n)$ it suffices to simulate $T_1,\dots,T_n$ on inputs of length at most $n$.
The function $f$ takes each value at most twice, so $f(n)\to\infty$.

If $T_i$ respects this bound, then $b_i$ cannot exist since $f(b_i)\le i$.
Even at lengths $n<i$ there are at most $f(n)\le n+1\le i$ labels.
Thus every total $T_i$ respecting $f$ has a polynomial-time selector under $\Qp$ by the
constant-label theorem. The time restriction matters here. No unbounded polynomial-time
computable $g\ge1$ can satisfy $g\le f$,
since the total transducer with outputs $1,\dots,g(n)$ on inputs of length $n$ would then
respect $f$ while having unboundedly many labels.